\documentclass[bibyear]{aa}
\usepackage{graphicx}
\usepackage{txfonts}
\usepackage{bm}
\usepackage{natbib}
\usepackage[dvipsnames]{xcolor}
\usepackage[colorlinks=true,linkcolor=MidnightBlue,citecolor=MidnightBlue,urlcolor=MidnightBlue]{hyperref}
\usepackage{enumitem}

\begin{document}

   \title{General AMD-stability criterion for multi-planet systems}

   \subtitle{}

   \author{J. Bodart
          \inst{1}
          \and
          A. C. Petit \inst{2} \and A.-S. Libert \inst{1}
          }

   \institute{naXys, Department of Mathematics, University of Namur, 61 Rue de Bruxelles, 5000 Namur, Belgium\\
              \email{justine.bodart@unamur.be, anne-sophie.libert@unamur.be}
         \and
             Université Côte
d’Azur, Observatoire de la Côte d’Azur, CNRS,  Laboratoire Lagrange, Nice, France\\
             \email{antoine.petit@oca.eu}
             }

   \date{Received 18 June 2026; accepted 9 December 2026}

  \abstract
  {The rapid growth in exoplanet discoveries has revealed a vast population of compact multi-planet systems, whose long-term dynamical stability remains a key question in celestial mechanics. Analytical frameworks based on secular dynamics and the Angular Momentum Deficit (AMD) have proven useful in characterizing orbital excitation, yet they fail to capture the complex behavior arising near mean-motion resonances, where resonant overlapping can trigger chaotic evolution.}
   {In this work, we present a generalized framework for evaluating the long-term stability of compact multi-planet systems, based on the AMD-stability criterion, which establishes a critical value for the AMD below which close encounters are avoided and the system can be considered stable. The new AMD framework extends the resonance overlap criterion previously proposed by various authors. Our goal is to provide a unified and computationally efficient criterion for stability.}
   {Our approach retains the simplicity of the AMD formulation while accounting for the effects of mean-motion resonances at all order, secular eccentricity diffusion and three-body resonances, which play a major role in the dynamics of compact multi-planet systems. The critical AMD value defined here is obtained by minimizing the system's AMD, subject to the constraint of resonance overlap for given mass and period ratios.  }
   {We show the performance of the proposed framework on several compact three-planet systems in first-order resonance, demonstrating good agreement with numerical results. Our general AMD-stability criterion provides a practical tool for quickly and easily assessing the stability of multiple systems and is designed to be broadly applicable to any multi-planet system whose masses, semi-major axes and eccentricities are known. We emphasize the importance of accounting for secular diffusion, which can impact the stability of the system and significantly shift the location of the chaotic boundary. Moreover, as we examine systems with small inclinations, we report a limitation of the present framework; the exchange of AMD between the degrees of freedom of eccentricity and inclination may occur on much longer timescales, which can lead to an overestimation of the destabilizing role of the inclination-based AMD and therefore the stability limit.}
   {}

   \keywords{planets and satellites: dynamical evolution and stability -- methods: numerical -- celestial mechanics }

   \maketitle
\providecommand{\nolinenumbers}{}
\section{Introduction}

Since the discovery of the first exoplanet orbiting a solar-type star in 1995 \citep{Mayor1995}, more than 6000 exoplanets have been identified, including over 1000 multi-planet systems\footnote{https://exoplanet.eu}. Among the systems discovered, many are compact super-Earth multi-planet systems \citep{borucki2011characteristics, fabrycky2014architecture}. These configurations exhibit remarkably low mutual inclinations and eccentricities \citep{johansen2012can, fang2012architecture, xie2016exoplanet}, indicating a high degree of coplanarity. Notably, the vast majority of these systems do not display resonant chains \citep{lissauer2011architecture, fabrycky2014architecture}. These discoveries collectively highlight that compact systems of intermediate-mass planets with small eccentricities and inclinations represent a very common outcome of planet formation around solar-type stars, challenging earlier paradigms that were largely shaped by the architecture of our own Solar System.

Data from multi-planetary systems observed by Kepler suggest that their configurations are primarily determined by the need for long-term dynamical stability \citep{johansen2012can, pu_wu_2015}.
Understanding the long-term stability of these systems is crucial in celestial mechanics, as the dynamical architecture of a planetary system constrains both its formation and evolution history \citep{laskar1996large, Chambers1996}. While direct N-body integrations provide reliable estimates of stability and empirical relations between orbital spacing and instability timescales \citep[e.g.,][]{Chambers1996, faber2007total, pu_wu_2015, obertas2017stability}, they remain computationally demanding when applied to large ensembles of systems or when performed over the lifetime of a system (typically $10^9$--$10^{10}$ orbits). Several studies have therefore explored the use of machine learning as a computationally efficient alternative for assessing long-term dynamical stability \citep[e.g.,][]{tamayo2020predicting, cranmer2020discovering}.

Analytical and/or semi-analytical approaches, which combine physical insight with computational efficiency, are therefore particularly valuable. Modeling the dynamical behavior of a multi-planet system is made possible by simplifying assumptions. A classical approach relies on the secular approximation, which describes the long-term evolution of orbital elements when averaged over the rapid, short-term fluctuations. This approximation is widely used because it significantly reduces the complexity of the problem while still capturing the essential dynamical behavior of many planetary systems. Under this assumption, the planet semi-major axes are conserved, and since the total angular momentum is always conserved, this implies that the Angular Momentum Deficit (AMD) is conserved as well. In this context, analytical criteria based on the AMD have been proposed \citep{laskar1997large, laskar2000spacing}. The AMD can be regarded as a measure of the degree to which a planetary system deviates from its circular and coplanar corresponding system. We will mainly refer to the AMD-stability criterion \citep{Laskar_2017}, which quantifies in terms of eccentricities and inclinations the dynamical excitation of a system, far from mean motion resonance (MMR), where the secular approximation is valid. Systems with a low AMD are generally more stable, while a high AMD indicates greater orbital distortions that can lead to orbit crossings and instability. Beyond its role in stability analysis, AMD is widely used to characterize systems \citep[e.g.,][]{he2020architectures, volk2020dynamical}.

However, this secular approximation is no longer valid for systems close to MMR. MMR occurs when the orbital periods of two planets are close to a ratio of small integers. In such a configuration, resonant interactions can strongly affect the orbital evolution, dominate the phase space structure and induce chaotic behavior, in particular where MMRs overlap \citep{Wisdom_1980}. To incorporate these effects, a stability criterion based on the overlap of first-order MMRs was initially formulated by \citet{Wisdom_1980} to describe the onset of chaos for the planar circular restricted three-body problem. This criterion defines a minimal dynamical separation between orbits: for separations smaller than this critical value, first-order MMR overlap. When such overlap occurs, resonance regions begin to intersect in phase space. Consequently, the motion of the system is no longer confined to a well-defined resonance island and trajectories can wander through a wider range of orbital configurations. This process can lead to a chaotic scattering of orbital elements over long timescales. The resonance overlap approach was generalized by \cite{Deck2013} to massive planets on eccentric orbits, for which chaos can occur at wider spacings than in the circular case. Indeed, the MMR widths depend on the eccentricities of the system and therefore become wider for larger eccentricities, enhancing MMR overlap. This criterion was later revisited by \cite{Hadden_2018}, using the concept of resonance optical depth (see Sect.~\ref{sec2}). An extension of this criterion to multi-planet systems was recently introduced by \citet{Tamayo_2021}, accounting for the two-body MMR between all pairs of adjacent planets by defining the total resonance overlap as a sum over neighboring pairs. The details of this formulation are presented in Sect.~\ref{sec2}. They also treated secular modulation of resonance
widths through Laplace-Lagrange theory. While the short-term Laplace-Lagrange theory provides a valuable framework for studying dynamical evolution, it fails to fully capture the slow diffusion of secular modes over longer timescales. Omitting these long-term secular effects can lead to an underestimation of the chaotic boundary.

While the dynamical understanding of MMR in the two-planet case has been the subject of numerous studies, the case involving three or more planets remains comparatively less explored. It has been shown that (zeroth-order) three-body MMRs  also play a crucial role in the dynamics of compact systems \citep{quillen2011three, Petit_2020}. They are particularly relevant for nearly circular orbits in multi-planet system. Furthermore, in such systems, \cite{Petit_2020} showed that the three-body MMRs can overlap. The slow chaotic diffusion caused by this overlap dominates the timescale, leading to system instability. Recently, \cite{rath2022criterion}
provided a study of three-planet MMRs near the intersection of two-planet MMRs. Thus, three-body MMRs constitute a fundamental mechanism for understanding the stability and long-term evolution of multi-planet systems.

In this work, we define a general stability criterion that incorporates the main ideas outlined above. In particular, we propose a new semi-analytical stability criterion considering two- and three-body MMRs, that merges the AMD-framework originally introduced by \cite{Laskar_2017} with the resonance overlap approach based on the optical depth \citep[e.g.,][]{Hadden_2018,Tamayo_2021}. Our method retains the simplicity of the AMD formulation while accounting for the effects of first-order two-body MMR, (zeroth-order) three-body MMR and secular diffusion. Since the difference in stability between two-planet and multi-planet systems becomes apparent as soon as there are three planets, we will focus here on three-planet systems; however it is important to mention that the criterion can be easily generalized to multi-planet systems. The criterion proposed is intended to be useful for the analysis of observations, such as the AMD-stability criterion, which has proven effective in characterizing observations and serves as a powerful tool for handling missing data \citep[e.g.,][]{bocchieri2026exonamd, hadden2026free, nari2026ropes}.

This paper is organized as follows. In Sect.~\ref{sec2}, stability criteria proposed for compact planetary systems are described, with particular emphasis on the AMD-stability framework and the optical-depth method. In Sect.~\ref{sec3}, we present a new general AMD-stability criterion and explain in detail the optimization problem behind it. Sect.~\ref{sec4} presents simulations of three-body planetary systems, in order to validate the criterion and highlight its efficiency for different dynamical regimes. Our discussion and conclusions are given in Sect.~\ref{sec5} and~\ref{sec6}.

\begin{figure*}
   \centering
   \includegraphics[width=\textwidth]{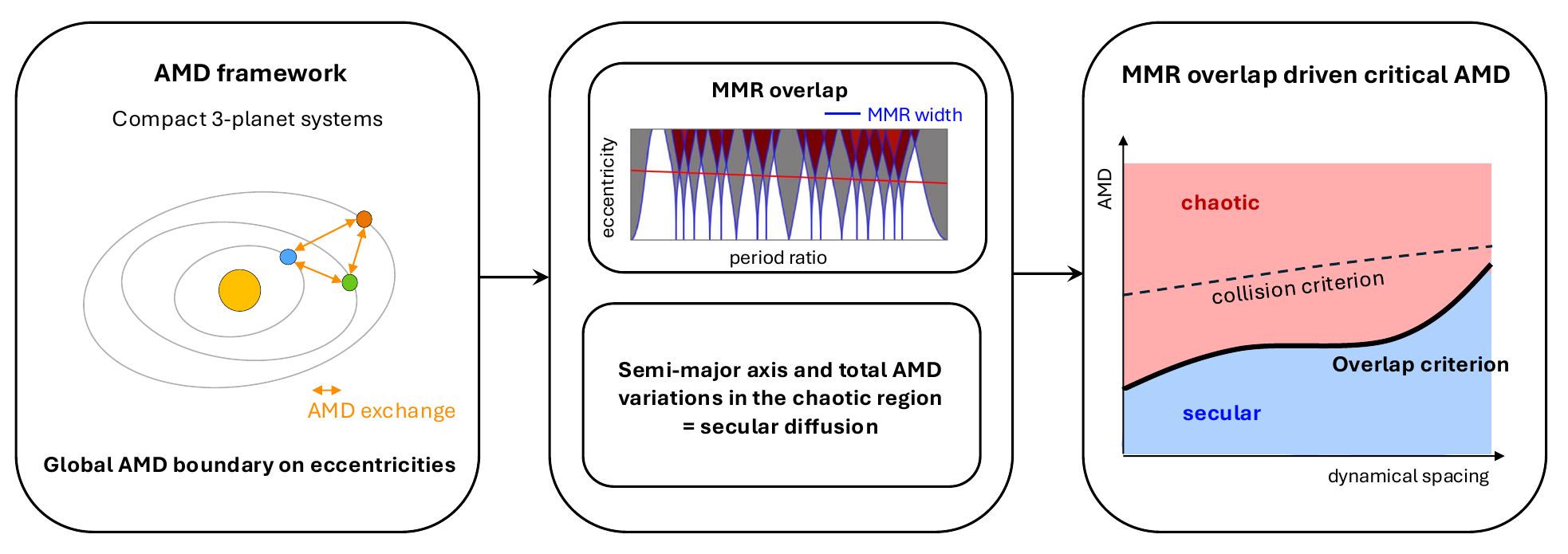}
  \caption{Sketch of the general AMD-stability criterion for compact three-planet systems.
(a) The AMD framework introduced in Sect.~\ref{sec_AMD}.
(b) Overlap criterion for two-body MMR  \citep[e.g.,][]{Hadden_2018,Tamayo_2021} presented in Sect.~\ref{sec_optical} and three-body MMR  \citep[e.g.,][]{Petit_2020} discussed in Sect.~\ref{three_body}, as well as secular diffusion for three and more planets.
(c) Our general stability criterion, as presented in Sect.~\ref{sec3}.}
   \label{skectintro}
\end{figure*}

\section{Overview of stability criteria}\label{sec2}

In this section, we review stability criteria previously introduced for compact planetary systems. We focus in particular on the AMD-stability framework in Sect.~\ref{sec_AMD}, the optical depth approach in Sect.~\ref{sec_optical}, and the three-body MMR criterion in Sect.~\ref{three_body}.

\subsection{AMD-stability}\label{sec_AMD}

A common way to assess stability is to consider the secular approximation. This approximation is valid for systems far from two-body MMR. In this approach, the semi-major axes are constant. A quantity commonly specified is the AMD \citep{laskar1997large},
which corresponds to the difference between (i) the norm of the angular momentum of a coplanar and circular system with the same values of the semi-major axis, and (ii) the norm of the angular momentum of the system, that is,
\begin{equation}\label{amdtotsyst}
  \mathrm{AMD} = \sum_{k=1}^{N} \Lambda_k \left(1 - \sqrt{1 - e_k^2}\cos{i_k}\right),
\end{equation}
where $m_k, a_k, e_k, i_k$ denote the mass, semi-major axis, eccentricity, and inclination of a planet $k$ $(k=1, \hdots, N)$, respectively, $\Lambda_k = m_k \sqrt{\mu a_k}$, with $\mu = \mathcal{G}m_0$, $\mathcal{G}$ the gravitational constant and $m_0$ the star mass.
When the effect of MMR can be neglected (that is if the MMR does not lead to change in semi-major axis), this quantity remains constant.

For two-planet systems, \cite{Laskar_2017} derived a stability criterion based on this quantity. They established a critical AMD threshold, derived from the collision condition, under which a system is considered AMD-stable. Indeed, if the AMD is sufficiently low, the eccentricities and inclinations remain bounded, preventing orbit crossing and close encounters and, therefore, ensuring long-term stability of the system. In contrast, a high AMD value can be redistributed among the planets, leading to eccentricities and/or inclinations large enough to induce close encounters or collisions, resulting in the system being likely chaotic. The critical AMD, $\rm{AMD_{crit}}$, is a function of the semi-major axes and masses only. Since gravity is a scale-free force, the ratio $\mathrm{AMD}/\mathrm{AMD}_{\mathrm{crit}}$ depends only on the semi-major axis ratio $\alpha=a_1/a_2$ and the planetary mass ratio $ m_1/m_2$ and the renormalized AMD, $\mathrm{AMD}/\sum_k \Lambda_k$. AMD conservation is ensured as long as the system is not close to a MMR for any distribution of AMD between the planets.

In the AMD framework, \cite{Laskar_2017} assume that all configurations of inclinations and eccentricities are allowed as long as, for fixed semi-major axes, the AMD (\ref{amdtotsyst}) remains preserved. This assumption enables analytical progress and provides an effective description of the chaotic secular dynamics considered in this context \citep{Laskar_2017,Petit_2017}. Although, it remains a strong hypothesis and it is unclear whether the dynamics are truly ergodic.  The most favorable system's configuration for orbit crossing considered by \cite{Laskar_2017} is anti-aligned planetary orbits. For given semi-major axes and eccentricities, the minimum radial distance between two orbits is reached when their pericenters are in opposition. These configurations provide the most favorable geometry for orbital crossing and thus constitute the most restrictive condition for stability.

\subsection{Optical depth}\label{sec_optical}

We present here the resonance overlap criterion based on the concept of optical depth, initially proposed by \cite{quillen2011three} for compact systems and then refined for two-planet problems by \cite{Hadden_2018}.

Building upon an integrable model for MMR of arbitrary order \citep{hadden2019integrable}, \cite{Hadden_2018} derived the expression for MMR widths, which depend on both semi-major axes and eccentricities. They showed that it is possible to estimate the critical eccentricity at which MMRs begin to overlap significantly. To this end, they defined a quantity called the resonance optical depth (also called resonance filling factor), $\tau$, which measures the fraction of phase space volume occupied by MMRs within a given region. Since each MMR covers a finite region of phase space, the optical depth thus provides a statistical measure of their cumulative overlap. A natural criterion for overlap is then obtained when this fraction reaches one, $\tau \simeq 1$, i.e., when resonances effectively fill the entire space and their interaction becomes significant, potentially leading to chaos.
This approach has the advantage of not requiring a detailed description of the structure of the resonance network, which can be complicated, relying instead on a global measure of its filling factor.

The two-planet optical depth of \cite{Hadden_2018} is therefore defined as a function of interplanetary separations and masses,
\begin{equation} \label{tau1}
    \tau_{12} \approx  \left(\frac{1.8 \ \epsilon^{1/4}}{1 - \alpha_{12}}\right)^2 \lvert \ln{(\tilde{e}_{12}})\lvert^{-3/2},
\end{equation}
with $\tilde{e}_{12}=\left\|\tilde{\bm e}_{12}\right\|$, where
\begin{equation} \label{etilde12}
   \tilde{\bm e}_{12} = \dfrac{ \bm{e}_2-\bm{e}_1}{1- \alpha_{12}},
\end{equation}
with $\bm{e}_{i}=e_i \exp(\iota \varpi_i)$ the eccentricity vector in the complex plane with  magnitude given by the eccentricity $e_i$ and direction given by the longitude of pericenter~$\varpi_i$, $\alpha_{12} = a_1/ a_2$ the semi-major axis ratio, and $\epsilon=\frac{m_1+m_2}{m_0}$ the planet-to-star mass ratio, where $1$ and $2$ denotes the inner and outer planet, respectively.

The quantity \(\tilde{\bm e}_{12}\) measures the relative eccentricity,
$ \bm e_2-\bm e_1$, normalized by the critical eccentricity for orbital crossing,
$e_{\mathrm{cross}} = 1-\alpha_{12}$, which depends only on the ratio of the semi-major axes. As shown in \cite{henon1986series}, the dynamics do not depend independently on the two eccentricity vectors, but rather on their vector difference.
The quantity $\tilde{\bm e}_{12}$ therefore characterizes the system’s proximity to the orbit-crossing condition, with values close to unity corresponding to configurations close to instability.
The critical eccentricity is obtained when $\tau_{12} = 1$ and is therefore given by
\begin{equation}\label{critexc}
    \tilde{e}_{12}^{\text{crit}} \approx \exp \left[ - \left(\dfrac{1.8 \epsilon^{1/4}}{1-\alpha_{12}}\right)^{4/3}\right].
\end{equation}

\citet{Tamayo_2021} extended the optical depth criterion of \cite{Hadden_2018} to multi-planet systems. They considered the effects of the two-body MMRs between all pairs of adjacent planets and defined the overlap criterion with the sum of the two-body optical depth (\ref{tau1}) of each pair of adjacent planets, namely
\begin{equation}\label{taudetamayo}
 \sum_{i=1}^{N-1}\tau_{i(i+1)} = 1.
\end{equation} Additionally, they studied the secular modulation of the eccentricities for three or more-body dynamics. Indeed, the secular modulation of eccentricities affects the growth and decay of MMR widths \citep[e.g.,][]{wisdom1985perturbative}. \cite{Tamayo_2021} showed that this effect is negligible in two-planet systems, leaving MMR widths unaffected, while it is significant for systems of three or more planets. Consequently, this modulation influences the MMR overlap and the stability limit. To include this effect, \cite{Tamayo_2021} considered the Laplace-Lagrange approximation and fixed the chaotic boundary where MMRs overlap at their greatest width observed along the  quasi-periodic Laplace-Lagrange evolution.

\subsection{Three-body MMR}\label{three_body}

Previous studies highlighted the importance of three-body MMR overlap in understanding the long-term evolution of compact planetary systems with initially circular orbits \citep[e.g.,][]{quillen2011three,Petit_2020}. In particular, the zeroth-order three-body MMRs are independent of eccentricity, making them relevant for the quasi-circular regime. It has been shown that the widths of these MMRs allow them to overlap for interplanetary separations significantly larger than the critical separation associated with two-body MMRs. In this work, we will use the optical depth as defined in \cite{Petit_2020} for three-body MMRs, namely
\begin{equation}\label{tau123}
    \tau_{123}= 6.55  M \frac{(\eta(1-\eta))^{3/2}}{\delta^4},
\end{equation}
where the generalized orbital spacing $\delta$ and the resonance locator $\eta$ in the case of a three-planet system are
\begin{equation}
    \delta = \dfrac{(1-\alpha_{12})(1-\alpha_{23})}{(1-\alpha_{12})+(1-\alpha_{23})}, \quad  \eta = \dfrac{P_1/P_2 - P_1/P_3}{1-P_1/ P_3 },
\end{equation}
and the mass ratio $ M$ is
\begin{equation}
    M  = \dfrac{\sqrt{m_1m_3 + m_2m_3 \eta^2 \alpha_{12}^{-2} + m_1 m_2 \alpha_{23}^2 (1-\eta)^2}}{m_0},
\end{equation}
with $\alpha_{ij}= a_i/a_j$ and indices $1,2,3$ denoting the innermost, middle and outermost planet, respectively.
\section{General AMD-stability criterion}\label{sec3}

We propose here a new general stability criterion, expressed in terms of AMD. This approach is based on the one of \cite{Laskar_2017}, in which the chaotic boundary was previously associated with the collision curve condition, and is now associated with the optical-depth overlap condition.
The choice of using the overlap criterion based on the optical depth is explained by the fact that if the system is below the limit $\tau=1$, large change in semi-major axis cannot exist, resulting in a bounded AMD. We discuss in Sect.~\ref{sec5} the limits of this hypothesis in the case of a system inside MMR.
This general criterion aims to provide a unified and computationally efficient description of stability.

A sketch depicting the idea of the general AMD-stability criterion is displayed in Fig.~\ref{skectintro}. Our method is designed for compact multi-planet systems and provides a critical AMD-value below which the system evolution is stable. We particularly pay attention to three-planet systems as they represent the smallest unit that captures all the relevant physics. Generalization to multi-planet systems is straightforward and can be achieved by identifying the most unstable triplet in a given system. The criterion takes into account two-body MMR overlap for all pairs of adjacent planets as argued by \cite{Tamayo_2021} and three-body MMR overlap as highlighted by \cite{Petit_2020}. Secular diffusion of eccentricities among the three planets is also considered in our criterion. We define the full expression for the optical depth $\tau$ considered here as the sum of the two-body optical depth for each pair of adjacent planets given by Eq.~(\ref{tau1}) and the optical depth $\tau_{123}$ given by Eq.~(\ref{tau123}), i.e.,
\begin{equation}\label{notretau}
 \tau= \tau_{12} + \tau_{23} +\tau_{123}.
\end{equation}

\begin{figure}[b]
    \centering
    \includegraphics[width=0.9\linewidth]{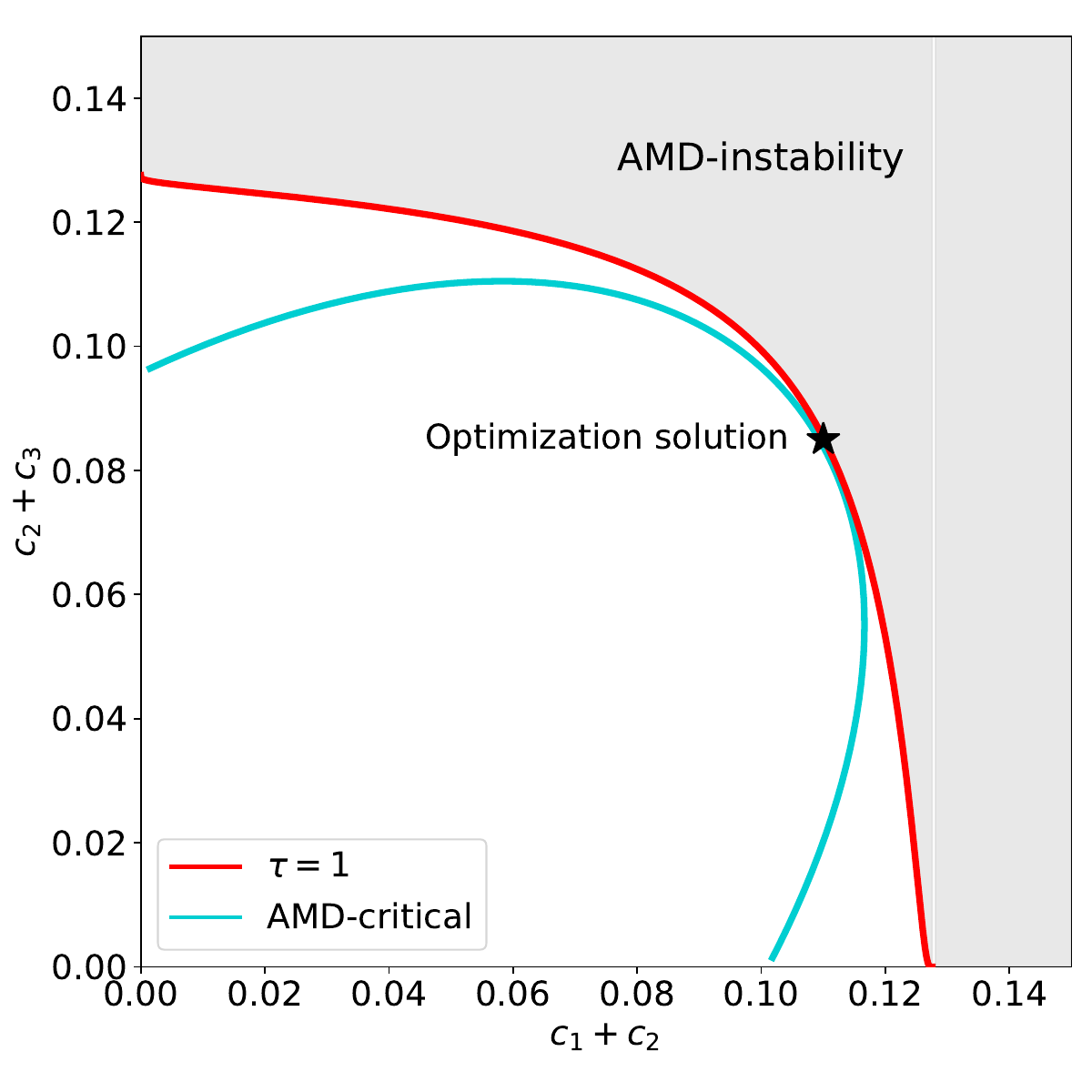}
    \caption{Representation of the optimization problem for the three-planet case, adapted from \cite{Petit_2017}.}
    \label{skecthopti}
\end{figure}

Due to secular diffusion, $\tau$ varies as the system explores all orbit configurations allowed by distributing the AMD along the different degrees of freedom \citep{Laskar_2017}.
Eventually, a sufficient condition for the system to remain stable is to assume that in the most favorable configuration possible, the optical depth remains smaller than 1.
In this case, the system is never fully overlapped, keeping the semi-major axis and AMD constant.

Based on the AMD framework \citep[e.g.,][]{Laskar_2017}, our stability criterion is therefore given by the optimization problem of minimizing the AMD under a given constraint.
We look for the critical AMD value such that the overlap becomes possible.
As in \cite{Petit_2017}, we adopt new variables $c_i$ for the eccentricities $e_i$,
\begin{equation}\label{c}
    c_i = \sqrt{2} \sqrt{1-\sqrt{1-e_i^2}} = e_i +  \mathcal{O}(e_i^3).
\end{equation}
The first-order approximation of $c_i$  remains accurate to within $3\%$ for $e_i \leq 0.5$, which is sufficient as we know that eccentricities in compact multi-planet systems are generally small \citep{lithwick2012extracting}.
In these variables, the new expression of the AMD (\ref{amdtotsyst}) becomes quadratic in $c_i$ and is written as
\begin{equation}\label{objectfunct}
    \mathrm{AMD} = \sum_{i=1}^N \frac{1}{2} \Lambda_i c_i^2.
\end{equation}
The optimization problem for three-planet systems in the case of two-body and three-body MMR overlap writes
\begin{equation}\label{opt_problem}
\boxed{
    \begin{aligned}
        & \min_{\bm{c}} \quad
        \text{AMD}(\bm{c},\bm{a}, \bm{m})
        = \frac{1}{2} \sum_{i=1}^3 \Lambda_i c_i^2 \\
        & \text{s.t.} \quad
        \tau_{12}(\bm{c},\bm{a}, \bm{m})
        + \tau_{23}(\bm{c},\bm{a}, \bm{m}) + \tau_{123}(\bm{a}, \bm{m}) = 1 \\
    \end{aligned}}
\end{equation}
where $\mathbf{c} = (c_i),\ \mathbf{a} = (a_i),\ \mathbf{m} = (m_i), \text{ for } i=1,2,3$. Since $\tau_{123}$ is independent of the optimization variables $\bm{c}$, it only shifts the admissible overlap level from $1$ to $1-\tau_{123}$. Consequently, the optimal eccentricity distribution is entirely determined by the pairwise overlap terms $\tau_{12}$ and $\tau_{23}$, while  $\tau_{123}$ merely rescales the critical AMD value. This criterion is described for three-planet systems but can be generalized for $N$-planet systems as we can consider individually triplets of planets to calculate a minimal AMD. It is also important to note that the two-planet case is naturally covered, since our criterion includes the instability of a two-planet system in its definition.

As argued in Sect.~\ref{sec_AMD}, we considered the system's worst configuration for stability: the case where orbits are anti-aligned. The norm $\tilde{e}_{ij}$ appearing in Eq.~(\ref{tau1}) can thus be rewritten as
\begin{equation}\label{normeexc}
     \tilde{e}_{ij} =\left\|\dfrac{\bm{e}_i - \bm{e}_j}{1-\alpha_{ij}} \right\|= \dfrac{e_i + e_j}{1-\alpha_{ij}} \approx \dfrac{c_i + c_j}{1-\alpha_{ij}},
\end{equation}
and leads to a formulation of the optical depth in Eq.~(\ref{notretau}) in terms of the variables $\bm{c}$, $\bm{a}$, and $\bm{m}$.

The solution of the optimization problem can be obtained analytically by using Lagrange multipliers, as in \cite{Laskar_2017},
\begin{equation}\label{systemchaos}
    \nabla_{\bm{c}} \text{AMD} = \lambda \nabla_{\bm{c}} \tau,
\end{equation}
and can be written as
\begin{equation}
\begin{aligned}
\begin{bmatrix}
\Lambda_1 c_1 \\
\Lambda_2 c_2 \\
\Lambda_3 c_3
\end{bmatrix}
=
\lambda
\begin{bmatrix}
\dfrac{\partial \tau}{\partial c_1} \\
\dfrac{\partial \tau}{\partial c_2} \\
\dfrac{\partial \tau}{\partial c_3}
\end{bmatrix}
=
\lambda
\begin{bmatrix}
\dfrac{\partial \tau_{12}}{\partial c_1} \\
\dfrac{\partial \tau_{12}}{\partial c_2} + \dfrac{\partial \tau_{23}}{\partial c_2} \\
\dfrac{\partial \tau_{23}}{\partial c_3}
\end{bmatrix}.
\end{aligned}
\end{equation}
Introducing the notation $\tau'_{12} = \partial \tau_{12}/\partial c_1$ and
$\tau'_{23} = \partial \tau_{23}/\partial c_3$, the system becomes
\begin{equation}
\left\{
\begin{aligned}
&\lambda\, \tau'_{12} = \Lambda_1 c_1,\\
&\lambda\, (\tau'_{12} + \tau'_{23}) = \Lambda_2 c_2,\\
&\lambda\, \tau'_{23} = \Lambda_3 c_3.
\end{aligned}
\right.
\end{equation}
Eliminating $\lambda$ gives the following relations, which are independent of the Lagrange multiplier:
\begin{equation}\label{newsystem}
c_2 = \frac{\Lambda_1 c_1 + \Lambda_3 c_3}{\Lambda_2},
\qquad
\frac{\Lambda_1 c_1}{\Lambda_3 c_3} = \frac{\tau'_{12}}{\tau'_{23}}.
\end{equation}
The calculations are not straightforward, as the expression of the derivative ${\partial \tau_{ij}}/{\partial c_i}$ is complex, and we will therefore opt for numerical resolution.
A detailed analytical resolution of the optimization problem for systems with low planetary eccentricities is given in Appendix~\ref{appendixB}.

For the numerical simulations, as the expression for the two-body optical depth in the optimization problem can be analytically complex, we use the following approximation
\begin{equation}\label{approxtau12}
\tau_{12} \approx \left( \dfrac{1.8 \epsilon^{1/4}}{1-\alpha_{12}}\right)^2\tilde{e}_{12}^{1/2} |1-\tilde{e}_{12}|^{-3/2}
\end{equation}
(see Appendix~\ref{appendixA} for the construction of the approximation).

Numerical optimization is solved using a sequential least squares programming (SLSQP) algorithm (SciPy).  This method is well suited to non-linear optimization problems with constraints  and allows both equality constraints and boundary conditions to be included. We provide the analytical gradient of the objective function in order to improve numerical stability and convergence efficiency. The convergence criterion is defined by a function tolerance of $10^{-11}$ in order to guarantee the robustness of the solution.

By solving the optimization problem (\ref{opt_problem}), we obtain the relative critical AMD, defined as
\begin{equation}
    \beta = \frac{\mathrm{AMD}}{\mathrm{AMD}_{\mathrm{crit}}},
\end{equation}
where $\mathrm{AMD}$ refers to the total AMD of the system considered. A three-planet system is considered AMD-stable if it satisfies the condition
\begin{equation}
     \beta < 1 \iff \mathrm{AMD} < \mathrm{AMD}_{\mathrm{crit}}.
     \label{eq:amdcrit}
\end{equation}
Let us note that $\mathrm{AMD}_{\mathrm{crit}}$ — and therefore the AMD-stability condition — depends only on the parameters $(\bm{a}, \bm{m})$.

In the optimization problem, the objective function (\ref{objectfunct}) is a positive definite quadratic form (as $\Lambda_i>0$), and is therefore strictly convex. However, the constraint function $\tau =1$, more complex, is neither concave nor convex  and we cannot easily conclude about a global unique solution of the optimization problem.  Minimization then amounts to finding the smallest AMD ellipsoid that is tangent to the constraint set. This tangency should occur at a single point for most semi-major axes and masses configurations but it is possible that several configurations of the eccentricities minimize the AMD under the overlap constraint. To this end, during our numerical optimization, we verify that the solution obtained is unique by testing various sets of initial conditions and by checking whether the numerical optimization was successful.
The optimization problem is illustrated in Fig.~\ref{skecthopti} for three-planet systems. The AMD and optical depth are expressed as functions of the variables $(c_1+c_2,c_2+c_3)$, while $c_2$ is optimized using Eq.~(\ref{newsystem}).

We emphasize that the multi-planet overlap criterion of \cite{Tamayo_2021} appears as a particular case of the present framework since the Laplace-Lagrange evolution of the eccentricity considered in their work is encompassed by the global AMD exchanges.

\section{Applications to three-planet systems}\label{sec4}

In this section, we will demonstrate the efficiency of the AMD-stability criterion for different dynamical regimes of compact three-planet systems. For this purpose, we perform a series of numerical simulations to quantify the criterion's ability to distinguish stable configurations from those likely to evolve chaotically. We compare the criterion performance to that of existing stability criteria, evaluating its accuracy over a selected range of initial conditions.
Particular attention is paid to systems close to MMRs, where dynamical interactions can be stronger. Let us recall that our criterion aims to assess the stability of regions where MMRs overlap (and does not treat MMR individually). These regions are neglected in the AMD secular approach \citep{Laskar_2017}, and capturing them provides a more accurate description of those strongly interacting dynamical zones. This analysis provides an essential reference point for validating the applicability of our criterion. To this end, we reproduce numerical experiments coming from earlier studies. To validate our model, we use the chaos indicator MEGNO \citep{cincotta2003phase} to distinguish chaotic from regular orbits.
\begin{figure*}
    \centering
    \includegraphics[width=0.95\textwidth]{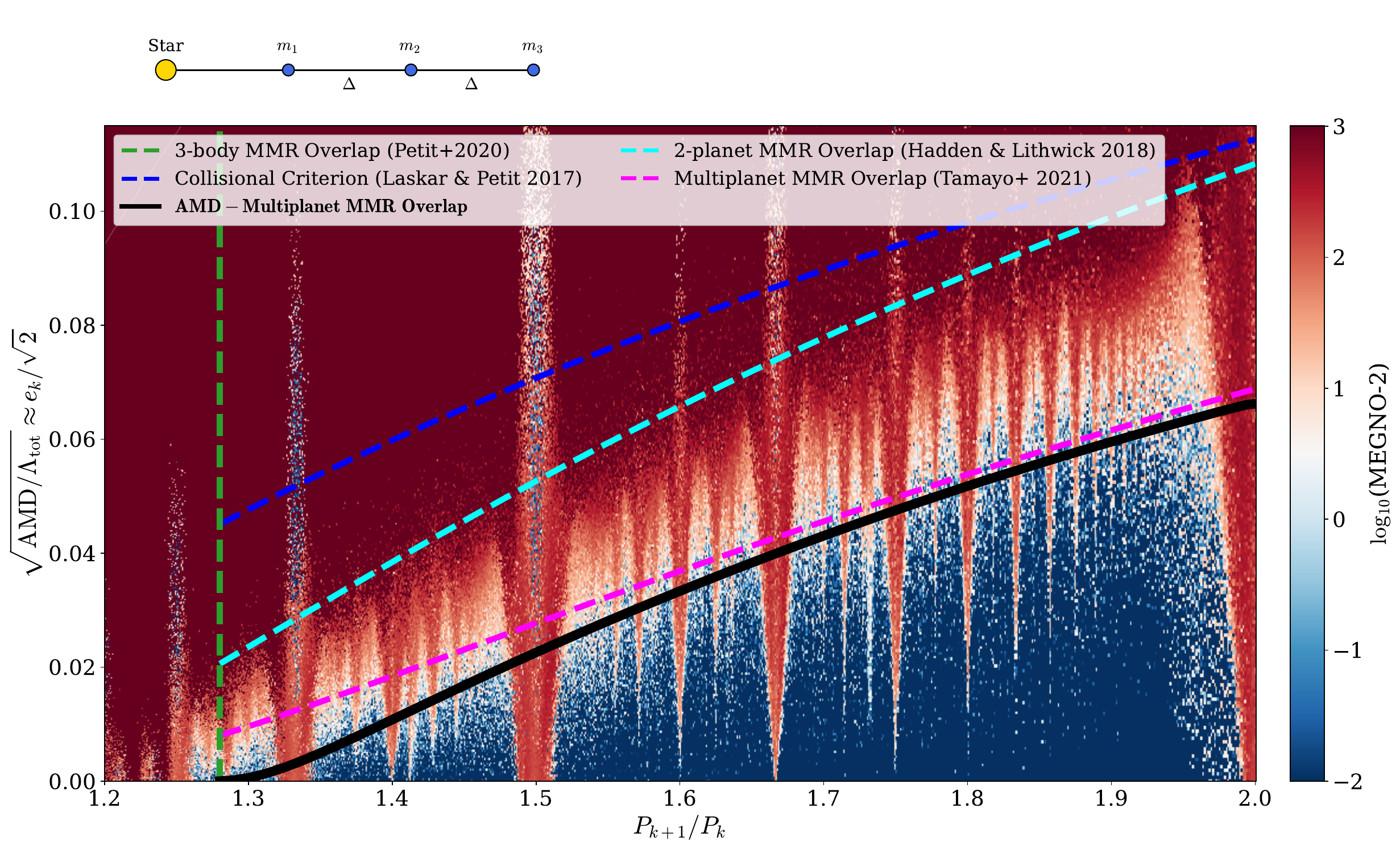}
     \caption{Chaotic boundaries in three-planet systems with equal masses and orbital spacings. The chaotic orbits (red) are distinguished from the regular ones (blue) by the MEGNO chaos indicator. For small separations (left of the dashed green line), chaos is primarily driven by the overlap of three-body MMRs \citep{quillen2011three, Petit_2020}. At larger separations, the chaotic boundary is due to two-body and three-body MMR overlap. The orbit-crossing condition of \citet{Laskar_2017} is represented by the blue dashed line, the two-body MMR overlap criterion of \citet{Hadden_2018} by the cyan dashed line, the multi-planet criterion of \citet{Tamayo_2021} by the pink dashed line and the general AMD-stability criterion by the solid black line.
}
    \label{compMEGNO}
\end{figure*}
For each simulation, we perform a numerical integration over $10^6$ orbits of the inner planet, using the WHFast symplectic integrator from the REBOUND N-body package. A fixed time step equal to $5\%$ of the inner orbital period is adopted as a reference value, following the commonly used rule of thumb from \cite{wisdom1992symplectic}. To ensure an accurate treatment of eccentric orbits, the time step could be reduced according to the effective orbital period at pericenter, as suggested by \citet{wisdom2015resolving}. The integration is stopped when two planets undergo a close encounter at less than $2$ Hill radii.

\subsection{General comparison}

We first analyze the same system configuration as in \citet{Tamayo_2021}, namely a system of three equal-mass planets ($10\,M_\oplus$) on equally spaced orbits with identical initial eccentricities.
To catch the imprint of the secular evolution, similarly to \cite{Tamayo_2021}, we initialize the orbital pericenters such that all secular eigenmodes are initially excited. This ensures a representative evolution of eccentricities and angular momentum exchange, which is essential for capturing the typical secular modulation, associated with MMR overlap and chaotic diffusion. In this configuration, chaos is primarily driven by the combined overlap of two-body and three-body MMRs on secular timescales.

The results are shown in Fig.~\ref{compMEGNO}, where a MEGNO stability map is displayed for period ratios between $1.2$ and $2$ and small eccentricities. On the $y$-axis, we choose to adopt $\sqrt{\mathrm{AMD}/\Lambda_{\rm{tot}}}$, a quantity proportional to the eccentricities for low AMD. Stable regions are colored in blue and unstable ones in red. The black line represents our general AMD-stability criterion. We also represent the following two-body criteria: the two-planet criterion of \citet{Hadden_2018}, corresponding to the overlap of adjacent two-body MMR (cyan dashed line) and the orbit-crossing condition of \citet{Laskar_2017} (blue dashed line).  As mentioned previously, the latter criterion tends to underestimate the occurrence of chaos due to MMR overlap. These two-body criteria are not satisfactory as the three-planet interaction plays an important role in the long-term evolution of the system, possibly creating chaos.

The three-body resonance overlap criterion of \cite{Petit_2020} is represented as the green dashed line. This instability threshold corresponds to the critical period ratio below which systems are chaotic at all eccentricities. For equal masses and separations (EMS), this critical period ratio is given by
\begin{equation}
    P_{2}/P_{1} \approx 1.27.
\end{equation}
By construction, the general AMD-stability criterion is consistent with the criterion of \cite{Petit_2020}, since it can be seen on Fig.~\ref{compMEGNO} that the curves of both criteria intersect for circular orbits.

The pink dashed line shows the multi-planet criterion of \citet{Tamayo_2021}. For the specific system set-up considered here, both curves are very similar. As discussed before, the multi-planet overlap criterion of \cite{Tamayo_2021} can be seen as a particular case of the general AMD criterion, since the Laplace-Lagrange evolution of the eccentricities is encompassed by the global AMD exchanges. Especially, the optical depth $\tau$ is maximized along  the secular (Laplace-Lagrange) evolution, leading to a quasi-equivalence between both approaches.

\begin{figure}
    \centering
    \includegraphics[width=\linewidth]{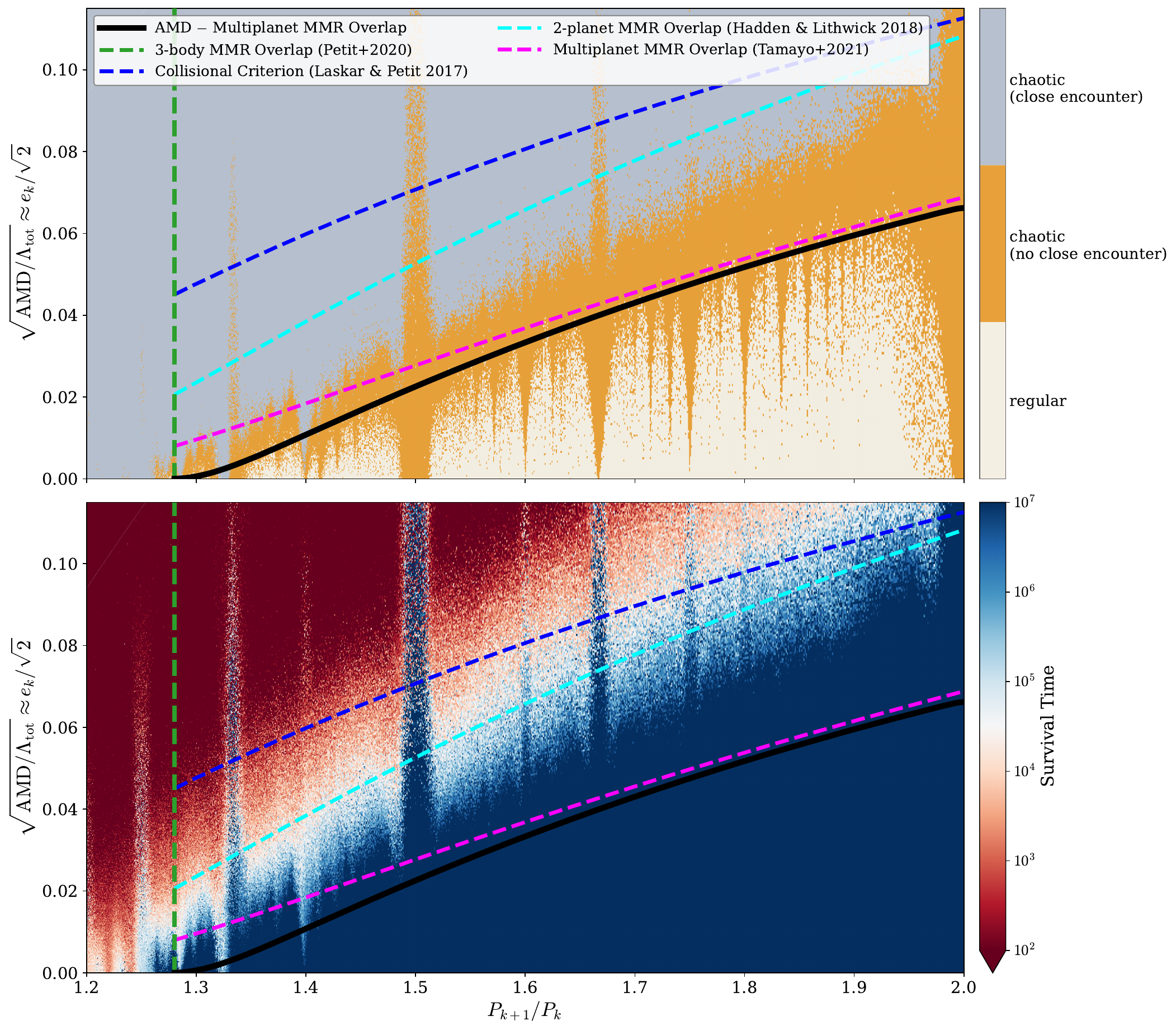}
    \caption{Same configuration as in Fig.~\ref{compMEGNO}, integrated up to $10^7$ orbits of the inner planet. (Top panel) Classification of the outcomes: regular systems, chaotic systems ($\rm{MEGNO} > 2.3$) that experienced no close encounter (yellow), and chaotic systems that experienced a close encounter (light gray). (Bottom panel) Survival time. Systems that survive the whole integration appear in dark blue.}
    \label{chaoticvsinstability}
\end{figure}

 We further investigate the fraction of systems indicated as chaotic by MEGNO on Fig.~\ref{compMEGNO} that actually undergo orbital instability. To this end, we track the occurrence of close encounters, defined as a planet--planet distance smaller than two Hill radii, over a longer integration period of $10^7$ orbits of the inner planet.
The top panel of Fig.~\ref{chaoticvsinstability} classifies the systems as regular systems, chaotic systems that did not experience any close encounter (yellow), and chaotic systems that experienced a close encounter (light gray). We find that close encounters are observed for systems located well above the general AMD-stability criterion curve, while the chaotic systems lying just above this curve did not experience any close encounter within the integration time.
The bottom panel of Fig.~\ref{chaoticvsinstability} shows the survival time of each system over $10^7$ orbits.
Systems located far above the general AMD-stability criterion become unstable within $10^2$--$10^3$ orbits.
As the AMD decreases towards the general AMD-stability criterion, the survival time increases progressively, reaching $10^5$--$10^6$ orbits near the two-planet MMR overlap limit of \cite{Hadden_2018}, while all systems below our criterion survive the entire integration. Observing the orbital instability of the yellow systems above our general criterion in the top panel of Fig.~\ref{chaoticvsinstability} would require longer integration time. Indeed, the destabilization of these systems is delayed by the AMD redistribution among the planets until a resonance overlap occurs, a mechanism discussed in Sect.~\ref{secularsection}.

The general AMD-stability criterion thus allows us to assess long-term stability by identifying systems in which the AMD is essentially preserved, such that they do not undergo close encounters over the long term. This criterion, in addition to being simple to implement, effectively distinguishes between chaotic and regular domains identified by MEGNO, and successfully reproduces the results of \cite{Tamayo_2021}. 

\subsection{Secular diffusion}\label{secularsection}

The general AMD-stability criterion inherently accounts for secular evolution, as this is the fundamental mechanism modeled by AMD-stability.
In this context, in order to study secular diffusion, we consider a particular case studied by \cite{Tamayo_2021}, where it was shown that secular dynamics must be taken into account to characterize dynamical stability, as it can significantly shift the location of the chaotic boundary. Secular diffusion occurs because angular momentum is redistributed over long timescales, leading to a slow evolution of the orbital configuration.
We compare our approach to the one of \cite{Tamayo_2021}, who considered secular evolution through (short-term) Laplace-Lagrange theory. This short-term secular description cannot fully capture the long-term diffusion of secular modes. Neglecting secular effects can result in an underestimation of the maximum MMR width over secular evolution, and therefore not fully capture the chaotic behavior arising from MMR overlap.
Systems that appear stable on short timescale may thus become unstable once secular diffusion is taken into account, as eccentricities can drift toward values that enable resonance overlap or orbital crossing.

To explore this effect, we consider the following three-planet configuration of \cite{Tamayo_2021}: a compact pair of planets of $10 M_{\oplus}$ perturbed by a distant Jupiter. The period of the inner planet is fixed at $P_1=1$, and $P_2$ varies between the 4:3 and 3:2 MMRs with the inner planet. The distant Jupiter of $1 M_{\rm Jup}$ is set at $P_3=3.2$, such that the distant planet is outside the 2:1 MMR.
The eccentricities are initialized such that the Laplace-Lagrange solution is dominated by a single active mode related to the inner pair of planets \citep{Tamayo_2021}.
Short-term Laplace-Lagrange theory states that the distant Jupiter does not induce any eccentricity change in the inner pair of planets during the secular evolution. For this reason, \cite{Tamayo_2021} considered the two-planet overlap criterion of \cite{Hadden_2018} ($\tau_{12}$) for the chaotic boundary to distinguish stable zones from unstable ones, neglecting $\tau_{23}$.
However, over long timescale, the AMD can be redistributed in all three eccentricity modes, such that the distant planet contributes to the secular evolution of the two inner planets. Therefore, the MMR widths will expand, leading to MMR overlap and possible chaos.
For our stability criterion, we consider all pairwise resonant interactions, namely $\tau_{12}$, $\tau_{23}$ and $\tau_{123}$.

\begin{figure}
    \centering
    \includegraphics[width= \linewidth]{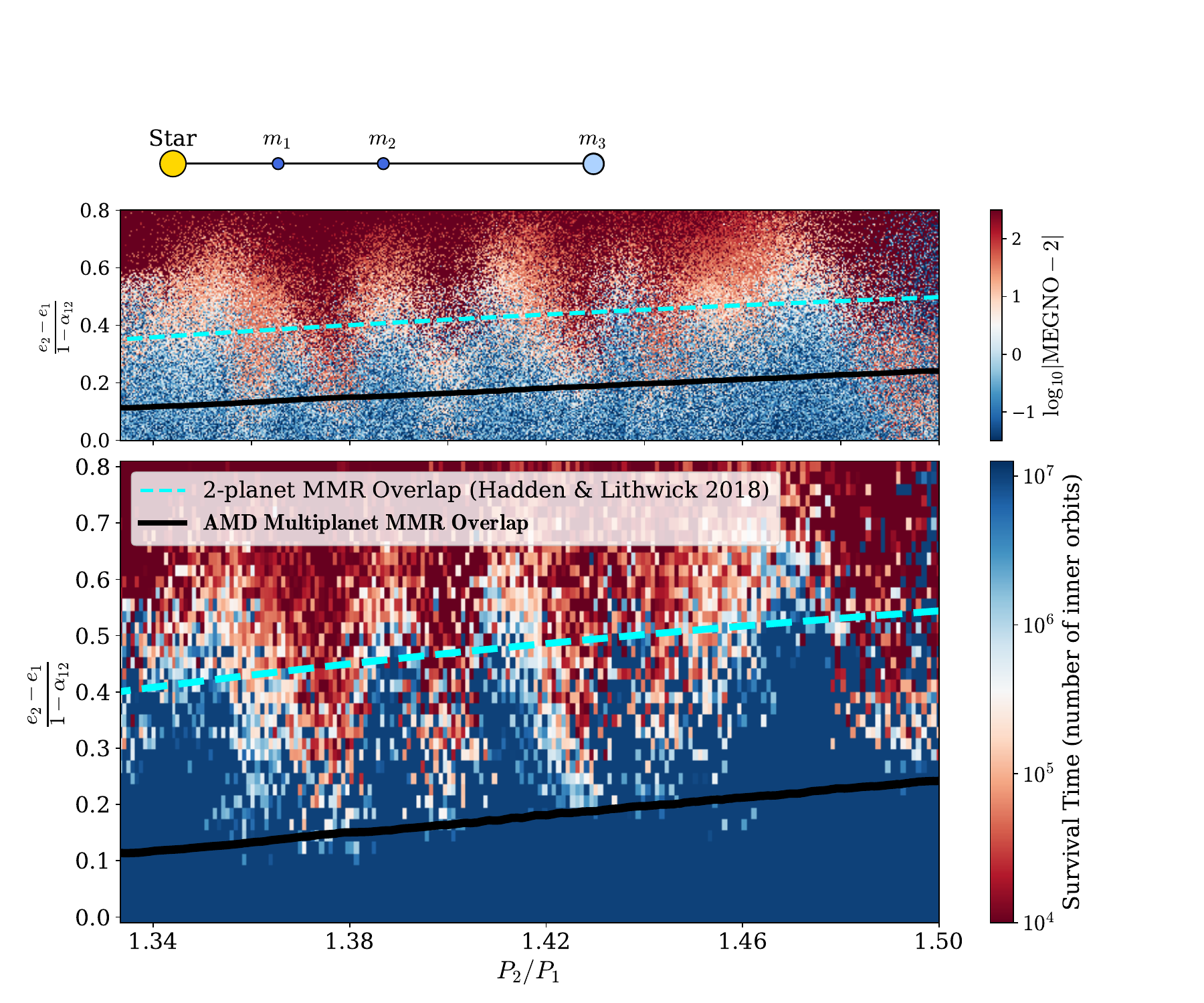}
    \caption{Two-planet stability limit (cyan dashed line) of \cite{Hadden_2018} and general AMD-stability criterion (solid black line) for systems consisting of a compact pair of planets perturbed by a distant Jupiter companion. (Top panel) MEGNO stability map over $10^5$ orbits. (Bottom panel) Instability times for integration up to $10^7$ orbits.}
    \label{diffusionfig}
\end{figure}

On the top panel of Fig.~\ref{diffusionfig}, we represent the stability dynamical map of this problem using the MEGNO chaos indicator over $10^5$ orbits. As in \cite{Tamayo_2021}, we use the quantity $\tilde{\bm{e}}_{12}$ (see Eq.~\ref{etilde12}) on the $y$-axis. As mentioned before, this quantity represents the relative eccentricity normalized by the critical eccentricity for orbit crossing and thus systems with different orbital separations can be compared using the same dimensionless scale. While the stability criterion of \cite{Tamayo_2021} (cyan dashed line) seems satisfactory, it does not capture the unstable behavior down to $\tilde{\bm{e}}_{12}\simeq 0.1$, a feature already noted in their paper. On the contrary, the general AMD-stability criterion (black line) captures well the stability limit for low eccentricities. This result is even more visible on the bottom panel of Fig.~\ref{diffusionfig}, which shows the system instability times measured for integrations up to $10^7$ orbits of the inner planet. The red regions represent systems with short survival times, while the blue regions have a survival time of at least $10^7$ orbits.  Our criterion successfully delineates stable zones from unstable zones, taking into account the secular diffusion of eccentricities.

\begin{figure}
    \centering
    \includegraphics[width=\linewidth]{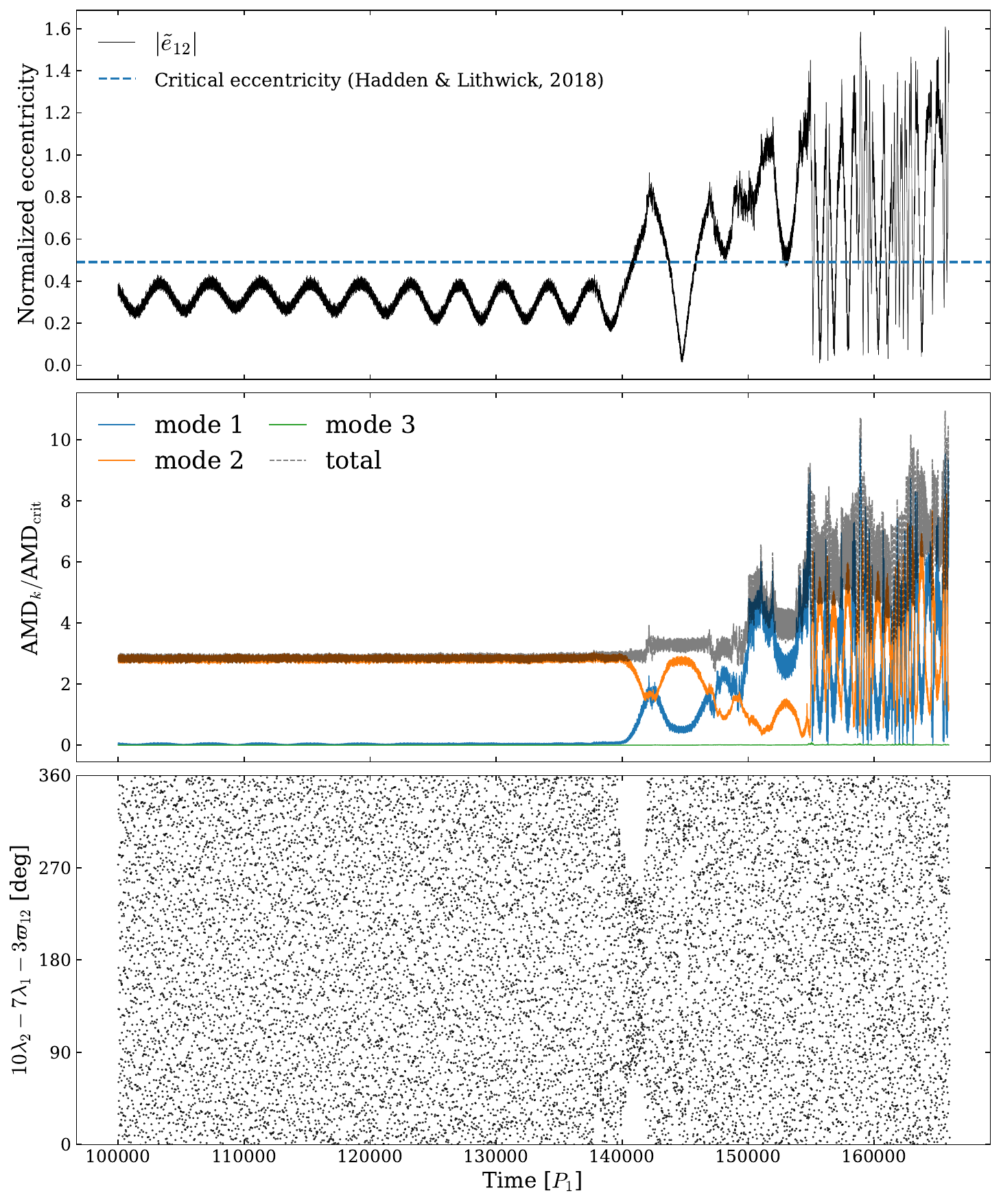}
    \caption{Evolution of an unstable system taken from Fig.~\ref{diffusionfig}, with $P_2/P_1 = 1.425$ and initial $|\tilde{e}_{12}| = 0.295$. (Top panel) Normalized eccentricity $|\tilde{\bm{e}}_{12}|$ of the inner pair (black). The dashed blue line shows the two-planet MMR overlap limit of \cite{Hadden_2018}. (Middle panel) $\rm{AMD}_k$ carried by the secular mode $k=1, 2, 3$ (colored lines) and total AMD (black dashed line), each normalized by the system’s critical AMD.  (Bottom panel) Resonant angle $10\lambda_2 - 7\lambda_1 - 3\varpi_{12}$. The temporary libration of this angle at $t \simeq 1.4\times10^5\,P_1$ coincides with an exchange of AMD between the first two secular modes, and the crossing of the overlap limit by the normalized eccentricity.}
    \label{mode_exchange}
\end{figure}

It is important to note that, in the example of Fig.~\ref{diffusionfig}, the transport of AMD as an exchange between the secular modes is driven by temporary resonant captures. To illustrate it, Fig.~\ref{mode_exchange} shows the evolution of an unstable system of Fig.~\ref{diffusionfig}, which is close to the 10:7 MMR. On the top panel, we represent the normalized eccentricity $|\tilde{e}_{12}|$ as a function of time, as well as the two-planet overlap limit of \cite{Hadden_2018}. We observe that the latter is crossed approximately at $1.4 \times 10^5 \ P_1$. The middle panel shows the system’s total AMD (black dashed line) and the AMD contained within each secular mode (colored lines), all normalized by the system’s critical AMD for two-planet resonance overlap as defined in \cite{Tamayo_2021} (Eq.~C4). The bottom panel represents the time evolution of the resonant angle $ 10 \lambda_2 - 7 \lambda_1 - 3 \varpi_{12}$, with $\varpi_{12}$ being the argument of the relative eccentricity vector $\tilde{\bm{e}}_{12}$ (Eq.~\ref{etilde12}). As in \cite{Tamayo_2021}, the system is initialized with all the AMD in the second secular mode.
At $t \simeq 1.4\times10^5\,P_1$, we observe a sharp exchange of AMD between the first and second modes, while the total AMD remains nearly constant, and the normalized eccentricity crosses the two-planet overlap limit. This time corresponds to the temporary libration of the resonant angle $10 \lambda_2 - 7 \lambda_1 - 3 \varpi_{12}$.  During this phase, the resonant forcing dominates over the secular Laplace--Lagrange evolution and alters the quasi-periodic evolution of the eccentricities. This new quasi-periodic regime persists until the critical threshold is reached, after which the system rapidly becomes unstable. This mechanism  is a common dynamical feature for unstable systems.  Since this mechanism relies on temporary captures into MMRs, which are not uniformly distributed over the considered period-ratio range, some regions have survival times longer than others (e.g., the blue region between $P_2/P_1=1.46$ and $1.5$ on Fig.~\ref{diffusionfig}).
While for this example the system's destabilization is driven by temporary capture into MMR which accelerates secular diffusion, destabilization could also be triggered by classical secular diffusion for system evolutions over much longer integration times.  It is also worth emphasizing that, whereas the secular framework applies only to planets far from MMR, the general AMD-stability criterion nonetheless performs well for systems in which the exchange of AMD between the secular modes is facilitated by temporary MMR capture. Evolution within an isolated MMR should almost preserve the AMD, as confirmed by the example in Fig.~\ref{mode_exchange}, where the temporary resonant capture redistributes the AMD among the secular modes, but only slightly alters its total value. This quasi-conservation of the AMD should be generic for systems temporarily trapped in isolated MMR. Since the general AMD-stability criterion simply compares the total AMD with the critical AMD, regardless of how the AMD is redistributed among the planets, we can expect it to remain valid even if the assumptions of the secular framework are not strictly satisfied during resonant phases.

\subsection{Systems with inclinations}

We focus now on compact three-planet systems with small (but non-zero) inclinations. Many of the observed systems exhibit inclinations that must be taken into account when defining a reliable stability criterion \citep{johansen2012can, fang2012architecture,xie2016exoplanet}.

The total AMD of a system depends on both eccentricities and inclinations (see Eq.~(\ref{amdtotsyst})).
This implies that an inclined system can reach the critical AMD threshold for instability while its coplanar counterpart  would remain stable. The budget of AMD stored in the inclination degrees of freedom contributes to the global instability budget, therefore shifting the chaotic boundary.
This feature was noted by \cite{Tamayo_2021} and arises naturally in our formalism. Nevertheless, the dynamical role of inclinations remains subtle. While we know it contributes to the total AMD, it is unclear how the inclination-related AMD can be effectively transferred into eccentricity and thereby drive chaos. It raises the question of how dynamically active the inclination-related part of the AMD really is. \cite{mogavero2023timescales} showed that in the context of the inner Solar System, eccentricity and inclination are essentially decoupled. This result is actually more general; the AMD distribution between the eccentricities and inclination modes barely exchanges for the typical compact exoplanetary system (Kuhn, Petit et al., in prep.).

\subsubsection{Model for distributing orbital inclinations}
When considering inclined three-planet systems, the orbital inclinations $i_k$ and the longitudes of ascending nodes $\Omega_k$ cannot be chosen independently if one wishes to work in a frame where the angular momentum remains aligned with the vertical direction. For this reason, we begin by defining a model that generates consistent sets of orbital inclinations and ascending node longitudes for our numerical simulations, assuming a prescribed fixed total angular momentum. The model must satisfy the following physical constraints:

\begin{enumerate}[label=\alph*)]
    \item Each planet $k$ has a fixed angular-momentum magnitude determined by its semi-major axis and eccentricity:
    \begin{equation}
        |\mathbf{L}_k| = m_k \sqrt{\mu a_k (1-e_k^2)},
    \end{equation}
    or, in normalized units (with $\mathcal{G}m_0 = 1$ and $m_k \ll 1$):
    \begin{equation}\label{eq:L_magnitude}
        |\mathbf{L}_k| = \sqrt{1-e_k^2} \sqrt{a_k}.
    \end{equation}
    \item The total angular momentum $\sum_{k=1}^N \mathbf{L}_k$ is aligned with the vertical axis.
\item The sum of the vertical components of the angular-momentum vectors reproduces a prescribed total vertical angular momentum $L_{z,\rm tot}$, which sets the overall inclination of the system: \begin{equation}\label{eq:amvertical} \sum_{k=1}^N L_{z,k} = L_{z,\rm tot} = L_{\rm tot} \cos i_{\rm tot}. \end{equation}
with $L_{\rm tot} = \sum_{k=1}^N |\mathbf{L}_k|  $ and a given typical inclination $i_{\rm tot}$. This characteristic inclination, $i_{\mathrm{tot}}$, represents the typical inclination of the system relative to a chosen reference plane. This quantity is well-defined from the system’s AMD by assigning a fraction of the AMD to the degrees of freedom of inclination. In other words, if a fraction of the total AMD is assigned to inclinations, then $i_{\mathrm{tot}}$ provides a measure of the system’s overall inclined orbital structure.
\end{enumerate}

Assigning the angles $(i_k, \Omega_k)$, consistent with the total angular momentum budget and while satisfying these constraints, is generally non-trivial. In particular, the total AMD must be distributed consistently between the eccentricity and inclination degrees of freedom. To overcome the difficulty of constructing such configurations, we introduce a mock dynamical model based on damped spring of fixed rest length that provides a systematic and robust approach that helps define these angles. A detailed description of the method is provided in Appendix~\ref{appendixC}.

\begin{figure}
    \centering
    \includegraphics[width=0.52\textwidth]{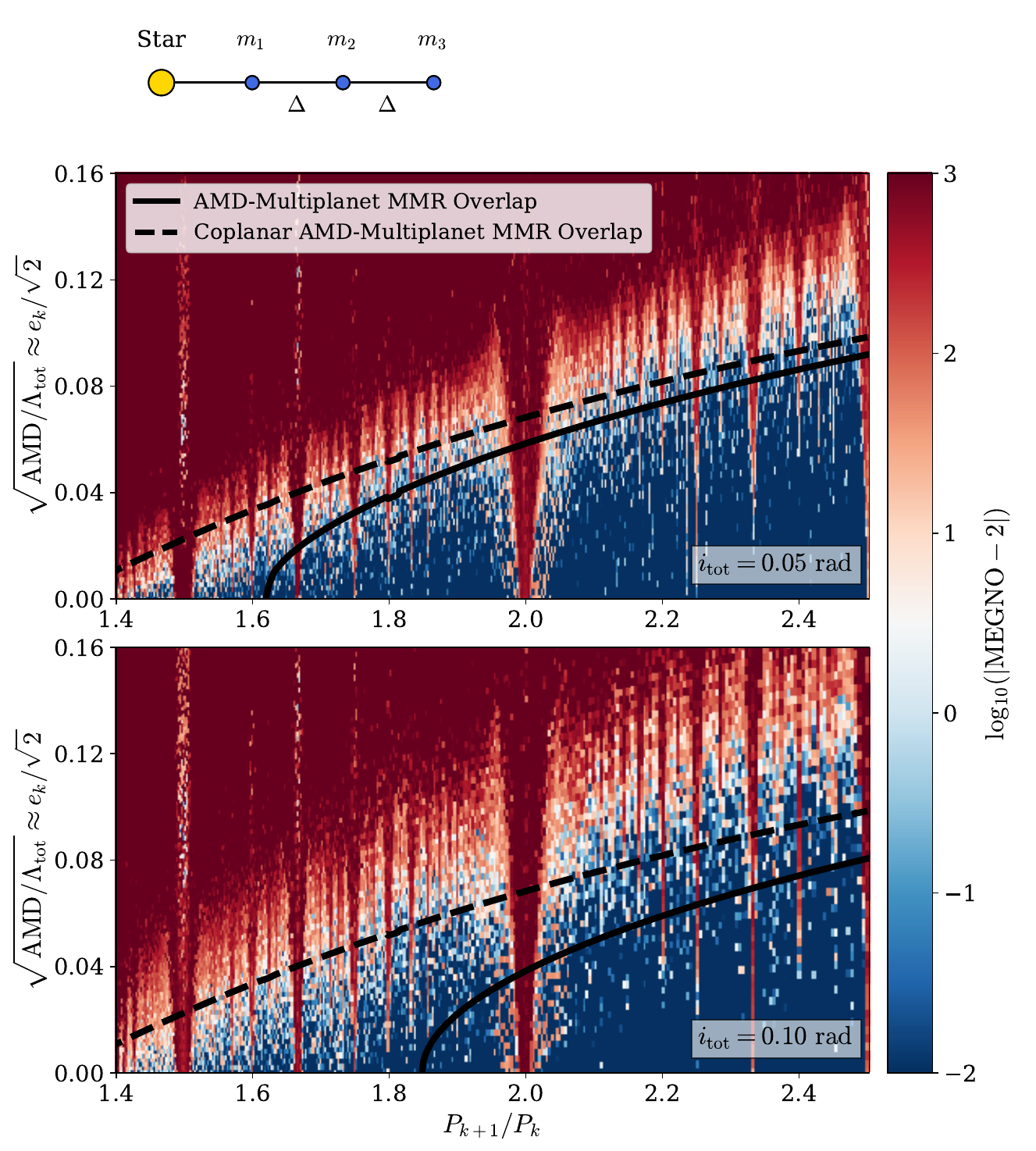}
    \caption{MEGNO stability maps and chaotic boundaries for inclined three-planet systems, with an averaged inclination of $i_{\mathrm{tot}} = 0.05$ rad (top panel) and $i_{\mathrm{tot}} = 0.1$ rad (bottom panel). As in Fig.~\ref{compMEGNO}, the system is composed of equal-mass planets ($10\,M_\oplus$) with equal orbital spacing. The general coplanar AMD-stability criterion is represented by dashed black line and the general AMD-stability criterion including inclinations by solid black line.}
    \label{inclinations}
\end{figure}
\subsubsection{Numerical simulations}

We first analyze the effect of introducing small inclinations into system configurations similar to those shown in Fig.~\ref{compMEGNO} (EMS systems composed of three planets of $10~M_\oplus$, with equal spacing). The inclinations and longitudes of ascending nodes were added following the spring-based model described in the previous section. We compare the AMD-stability criterion in two cases: considering the inclinations and assuming a coplanar system.
The MEGNO stability maps are plotted on  Fig.~\ref{inclinations} for two different values of $i_{\mathrm{tot}}$.
We again choose to plot on the $y$-axis the eccentric component of the AMD (that is the AMD the system would have if it was coplanar).
Indeed, in our simulation set-up, each system gets the same inclination  contribution to its AMD, essentially offsetting the $y$-axis of the coplanar case (Fig.~\ref{compMEGNO}).
Yet, the total AMD budget is higher, which leads to lowering the critical curve as the criterion \eqref{eq:amdcrit} can be expressed as
\begin{equation}
    \mathrm{AMD}_e < \mathrm{AMD_{crit}}-\mathrm{AMD}_i
\end{equation}
if we solve for the initial eccentric AMD.
As a result, the range of the period ratio under consideration should be extended to 2.5, since otherwise most of the simulations shown in Fig.~\ref{compMEGNO} would be considered unstable.
In Fig.~\ref{inclinations} (top panel), we consider an average inclination of $i_{\mathrm{tot}} = 0.05~\mathrm{rad}$.
The main transition from chaotic to a stable system still occurs around the curve computed assuming coplanarity, although we can note that the MEGNO is slightly higher in between the two curves than in the similar region in Fig.~\ref{compMEGNO} for truly coplanar systems.
For a higher average inclination, $i_{\mathrm{tot}} = 0.1~\mathrm{rad}$ (bottom panel), the full critical AMD curve fails to match the transition as the AMD budget locked in inclination is too large.
However, we still observe at small separations (period ratio below 1.6), an enhancement in the MEGNO.
We attribute these discrepancies to the timescale of our simulations, which are performed over $10^6$ orbits, whereas AMD diffusion should occur over much longer secular timescales. As a result, the AMD in eccentricity and inclination does not have enough time to fully exchange, the system behaving as if it was effectively coplanar. While not long enough to efficiently probe whether exchanges between eccentricity- and inclination-based AMD happen on longer timescales, our results may still be valid, as these two quantities can be considered quasi-integral of motion for the systems considered here (Kuhn, Petit et al., in prep).

More surprisingly, we observe in this set-up that at larger period ratio separations (beyond the 2:1 MMR), larger mutual inclinations $i_{\mathrm{tot}}$ lead to more stable configurations, even in regions where the coplanar criterion predicts instability (i.e., for systems above coplanar stability threshold).
We interpret this effect as resulting from interactions that are, on average, weaker in 3D than in 2D, which slows down the chaotic dynamics. Consequently, configurations with significant inclination may appear more stable over short integration times, even though they are formally closer to instability in terms of total AMD.  Therefore, moderate eccentricities alone are not sufficient to strongly influence dynamical behavior.

\begin{figure}
    \centering
    \includegraphics[width=\linewidth]{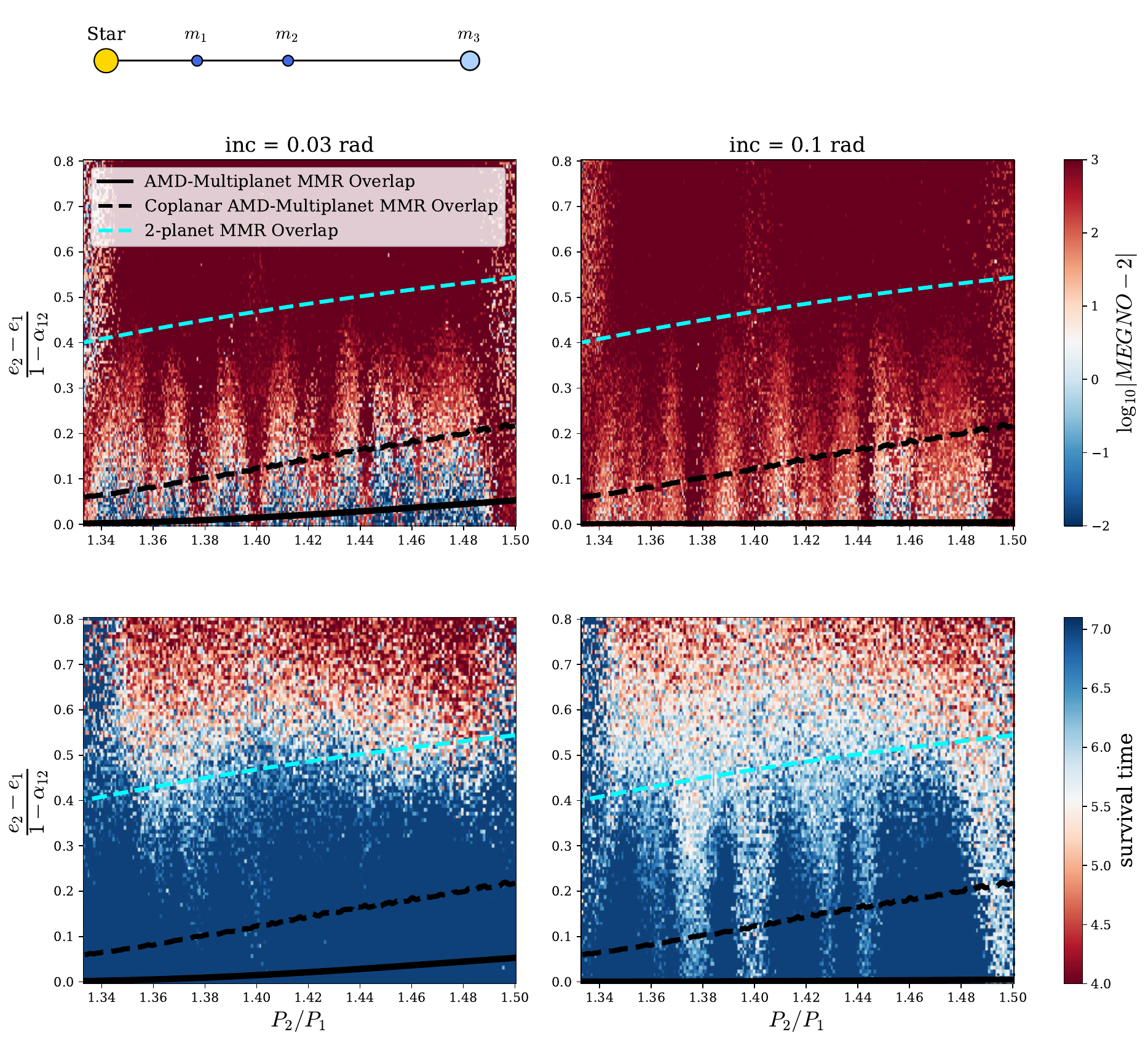}
    \caption{Chaotic boundaries for inclined systems consisting of a compact pair of planets perturbed by a distant Jupiter companion (same configuration as in Fig.~\ref{diffusionfig}), with an averaged inclination of $i_{\mathrm{tot}} = 0.03$ rad (left panels) and $i_{\mathrm{tot}} = 0.1$ rad (right panels). The general coplanar AMD-stability criterion is represented by dashed black line, the general AMD-stability criterion including inclinations by solid black line and the two-planet stability limit \citep{Hadden_2018} by cyan dashed line. (Top panels) MEGNO stability map over $10^5$ orbits. (Bottom panels) Instability times for integration up to $10^7$ orbits.}
    \label{tamayoinclinations}
\end{figure}

Beyond this first experiment showing the limitation to account for the entire AMD in a stability criterion, we investigate whether this effect would also hold in configurations where we observed secular diffusion between the eccentricity modes.
We incorporate small inclinations into system configurations similar to those shown in Fig.~\ref{diffusionfig} (pair of two $10 M_\oplus$ planets under the influence of a distant $1M_{\mathrm {Jup}}$ perturber). As for the previous set-up, inclinations and longitudes of ascending nodes were added following the spring-based model.
We keep the same eccentricities as in Sect.~\ref{secularsection}.
As in the case of EMS systems, including the inclination into the critical AMD leads to a lower threshold in eccentricity before being considered AMD-unstable.
In Fig.~\ref{tamayoinclinations}, we consider an average inclination of $i_{\mathrm{tot}} = 0.03~\mathrm{rad}$ (left panels) and a higher average inclination, $i_{\mathrm{tot}} = 0.1~\mathrm{rad}$ (right panels). In the top panels, we show the MEGNO stability maps for both cases and we plot the system instability times in the bottom ones.

In the case of low inclinations, our criterion predicts that only almost circular configurations would remain AMD-stable. For the high inclination case, all considered systems are AMD-unstable.
Comparing the MEGNO maps to the coplanar case plotted in Fig.~\ref{diffusionfig}, in both cases, there is a clear expansion of the unstable region up to the full criterion. This effect was already present in \cite{Tamayo_2021}, although the quantitative comparison is not possible since they initialized the inclination randomly rather than realigning the system (this effectively cuts in half the mutual inclinations).

However, the features in instability times shown in Fig.~\ref{diffusionfig} going down to the coplanar AMD-stability curve are strongly affected by the inclination.
For $i_{\mathrm{tot}} = 0.03~\mathrm{rad}$ (bottom left panel), systems between the two-planet stability curve and the coplanar AMD-stability line are, on average, more stable, as the probability of close encounters decreases for the spatial case \citep{Rice2018}. On average, instability times are longer than in the coplanar case.
We still observe a handful of systems becoming unstable down to the full AMD-stability curve.
We expect that on longer timescale, most of the AMD-unstable systems would eventually become unstable.
For higher inclinations ($i_{\mathrm{tot}} = 0.1~\mathrm{rad}$), we retrieve a similar plot as in the coplanar case although with longer instability times.
Indeed, we observe unstable systems down to circular initial orbits along individual MMR (such as the 3:2 or the 7:5). These larger MMRs may accelerate the general instability process allowing us to observe the instability. It results that in this set-up, exchanges between the inclination and eccentricity degrees of freedom are possible and the AMD framework successfully accounts for the observed instability.

\section{Discussion}\label{sec5}
The case of the major MMRs (e.g., 3:2, 2:1, etc.), which appear as red regions in the MEGNO maps that extend below the stability limit curve, is more complex and needs further examination.
Within the framework of \cite{Hadden_2018}, the advantage of the optical depth approach is that it does not study MMRs individually and the key to this approach is to average over orbital separation and dynamical distance. This allows for the smoothing of resonant network structures, which can be complex. We could treat the major MMRs individually, i.e. avoid applying a global analytical stability criterion within resonant regions. Indeed, these MMRs can host both stable and unstable substructures, meaning that a generic stability criterion is not sufficient to describe their behavior.
The use of an analytical criterion remains useful for performing an initial screening of the parameter space and excluding some unstable regions. However, as soon as the system approaches a MMR, a more in-depth dynamical analysis is required to understand its underlying behavior.
Finally, further study is needed on the effect of chaotic diffusion within and around MMRs. The question of whether this diffusion should be explicitly taken into account in the stability analysis remains open and will require further research.

In general, we highlighted in Sect.~\ref{sec4} the limits of the AMD approach to derive the most accurate criterion if the secular diffusion is not able to reach the most favorable configuration.
While a complete study of the secular dynamics of stable systems remains to be done, it is critical to understand that the AMD-stability provides a sufficient criterion for stability as it only forbids systems below a certain value to reach large scale chaotic region which eventually leads to collisions.
In that light, the criterion provided here finally addresses the main weakness of the original AMD-stability approach \citep{Laskar_2017} by providing a robust criterion to remain secular at all times.

\section{Conclusion}\label{sec6}

In this work, we addressed the fundamental question of dynamical stability in compact multi-planet systems. Such systems are sensitive to secular diffusion and MMR overlap, making it particularly challenging to establish stability criteria.

Building on the framework of AMD-stability introduced by \cite{Laskar_2017}, which provides a global AMD-measure of the dynamical excitation of a planetary system, we introduced a general criterion for compact multi-planet systems close to MMRs, derived from both two-body and three-body MMR overlap condition. Previously, this criterion was deduced from the collision condition. We also argued that three-body MMRs play an important role as well. For initially circular three-planet systems, chaos can arise at larger orbital separation due to the overlap of three-body MMRs, which are independent of eccentricity and can possess significant widths \citep{Petit_2020}.

The MMR overlap criterion, first introduced by \citet{Wisdom_1980}, was revisited by \cite{Hadden_2018} for two-planet systems by considering the optical depth, which provides a quantitative framework for calculating MMR widths and their overlap in phase space. \cite{Tamayo_2021} extended this criterion to multi-planet systems, approximating the chaotic boundary by summing the optical depth of all pairs of planets. This approach, proposed within the Laplace–Lagrange secular framework, highlighted how the secular modulation of eccentricities influences MMR widths and their overlap for three or more planet systems.

The main advantages of the general AMD-stability criterion lie in its general applicability and ease of use. Unlike approaches based on the Laplace-Lagrange theory (short-term), this criterion relies on long-term secular chaos and is therefore relevant when the dynamics require more time to evolve, thus avoiding an underestimation of the maximum MMR width, which could lead to their overlap and, consequently, to chaos. Once the critical AMD value has been calculated, it can be compared directly with the system’s total AMD value to determine whether the configuration is stable or requires further analysis (for example, when the system is close to a major MMR).

To validate our approach, we compared our criterion with existing ones through different numerical simulations. These simulations allowed us to delimit the chaotic boundary in parameter space for three-planet systems, using MEGNO chaos indicator \citep{cincotta2003phase} to distinguish between regular and chaotic orbits. In this work, we based our simulations on \cite{Tamayo_2021}. The different system configurations studied in this work confirmed that our criterion reproduces the chaotic boundary. In the case of EMS, our results replicate the behavior observed by \cite{Tamayo_2021}, since their criterion can be interpreted as a special case of the general AMD-stability criterion. By studying secular diffusion, we showed that taking into account the system’s total AMD, including contributions from distant perturbers such as a Jupiter-mass companion, and applying secular chaos dynamics rather than Laplace-Lagrange theory allow us to correctly account for the secular diffusion of eccentricities, which can occur on much longer timescale and thus influence MMR overlap. Our stability curves appear at lower eccentricities than those predicted by Laplace-Lagrange theory, leading to a better estimate of instability. Furthermore, the general AMD-stability criterion allows us to examine the impact of introducing small mutual inclinations to system configurations. We observed that the dynamical role of inclinations remains an open question. Indeed, over short timescale, the effective exchange between the AMD in eccentricity and inclination may be limited, leading to an inaccurate estimation of the impact of eccentricity on MMR overlap, and therefore of the stability limit (see Kuhn, Petit et al., in prep). Our numerical experiments show that incorporating inclinations can have different effects based on the considered set-up: in some cases, systems can become more chaotic, while in others it reduces the probability of collisions and close encounters, resulting in more stable dynamics. Consequently, the precise impact of the degrees of freedom of inclinations on long-term stability warrants further investigation and requires a more detailed dynamical analysis.

In summary, the general AMD-stability criterion unifies the treatment of two- and three-body MMRs within the AMD-stability framework, and provides a robust tool for identifying the onset of chaos in compact multi-planet systems ($2$ or more planets). We believe this approach offers a significant step toward a comprehensive understanding of the long-term dynamical architecture of extrasolar planetary systems.
\section{Data availability}\label{sec7}
A Python implementation of the general AMD-stability criterion presented in this paper is publicly available at \url{https://github.com/justinebodart/General-AMD-stability-criterion.git}.

\begin{acknowledgements}
    We thank the referee, Sam Hadden, for a careful and insightful review, in particular for pointing out the diffusion mechanism described in Fig.~\ref{mode_exchange}.  Computational resources have been provided by the Consortium des Equipements de Calcul Intensif (CECI), funded by the Fonds de la Recherche Scientifique de Belgique (F.R.S-FNRS) under grant No. 2.5020.11 and by the Walloon Region.
     AP has been supported by the French government, through the $ \mathrm{UCA^{J.E.D.I.}} $ Investments in the Future project managed by the National Research Agency (ANR) with the reference number ANR-15-IDEX-01
\end{acknowledgements}

\bibliographystyle{aa}
\bibliography{refs}
\begin{appendix}
\section{Analytical expression of the stability criterion in the low eccentricity case}\label{appendixB}

In this appendix, we give a  detailed analytical resolution of the optimization problem for systems with low planetary eccentricities.

Using the approximation of the two-planet optical depth given in Eq.~(\ref{approxtau12}), the derivative $\partial \tau_{ij} / \partial c_i$ is given by
\begin{equation}
\frac{1}{1-\alpha_{ij}}\left( \dfrac{1.8\, \epsilon^{1/4}}{1-\alpha_{ij}} \right)^{2}  \left(\frac{c_i+c_j}{1-\alpha_{ij}} + \frac{1}{2} \right) \left[
\left({\frac{c_i+c_j}{1-\alpha_{ij}}}\right)\;
\left| 1 - \frac{c_i+c_j}{1-\alpha_{ij}} \right|^{5}\right]^{-1/2}
\end{equation}

For low eccentricities, the two-planet optical depth (\ref{tau1}) can be approximated
as \citep{Tamayo_2021}
\begin{equation}\label{tau2_repeat}
\tau_{ij}^{\mathrm{approx}} \approx
\left( \frac{2.9\,\epsilon^{1/4}}{1-\alpha_{ij}} \right)^2
\frac{c_i + c_j}{1-\alpha_{ij}}
\equiv \tau'_{ij} (c_i + c_j),
\end{equation}
where
\begin{equation}\label{beta_def}
\tau'_{ij} = \frac{8.41\,\epsilon^{1/2}}{(1-\alpha_{ij})^{3}},
\end{equation}
and the approximation holds for
\[
\frac{c_i+c_j}{1-\alpha_{ij}} \lesssim 0.4.
\]
In the low-eccentricity regime, the partial derivatives
\begin{equation}\label{betaapprox}
\partial \tau_{ij}^{\mathrm{approx}} / \partial c_i = \tau'_{ij}
\end{equation}
are constant and independent of the eccentricities.

The aim is to solve the system (\ref{newsystem}) and obtain analytical expressions for $c_1$, $c_2$ and $c_3$ that minimize the AMD under the MMR overlap constraint, for given planetary masses and period ratios. In the low-eccentricity case, contrary to the general case, the expressions of $\tau'_{12}$ and $\tau'_{23}$ (\ref{betaapprox}) are independent of $c_1$, $c_2$, and $c_3$, which considerably simplifies the analysis. To solve analytically the problem, we decide to express $c_1$ and $c_3$ in terms of $c_2$. Let us define the ratio
\begin{equation}
r := \frac{\tau'_{12}}{\tau'_{23}}.
\end{equation}
From the second equation of (\ref{newsystem}), we have
\(\Lambda_1 c_1 = r \Lambda_3 c_3\).
Substituting this relation in the first equation of (\ref{newsystem}) gives
\begin{equation}
\Lambda_2 c_2 = \Lambda_1 c_1 + \Lambda_3 c_3
= \Lambda_3 c_3 (r+1),
\end{equation}
hence
\begin{equation}\label{c3_vs_c2}
c_3 = \frac{\Lambda_2 c_2}{\Lambda_3 (r+1)}
\end{equation}
and
\begin{equation}\label{c1_vs_c2}
c_1 = \frac{r \Lambda_3 c_3}{\Lambda_1}
= \frac{\Lambda_2 c_2}{\Lambda_1} \frac{r}{r+1} = \frac{\Lambda_2 c_2}{\Lambda_1\left(1+1/r\right)}.
\end{equation}

The MMR overlap condition in the low eccentricity case can be written as
\begin{equation}\label{newoverlapcond}
\tau_{12}^{\mathrm{approx}} + \tau_{23}^{\mathrm{approx}} + \tau_{123}= 1 ,
\end{equation}
with $ \tau_{12}^{\mathrm{approx}} = \tau'_{12} (c_1 + c_2) $ and $
\tau_{23}^{\mathrm{approx}} = \tau'_{23} (c_2 + c_3). $ By using (\ref{c3_vs_c2}) -- (\ref{c1_vs_c2}), we obtain
\begin{equation}
\tau_{12}^{\mathrm{approx}} + \tau_{23}^{\mathrm{approx}}
= c_2 \left[
(\tau'_{12}+\tau'_{23}) +
\frac{\Lambda_2}{\tau'_{12} + \tau'_{23}}
\left( \frac{{\tau'_{12}}^2}{\Lambda_1} + \frac{{\tau'_{23}}^2}{\Lambda_3} \right)
\right].
\end{equation}
For compactness, we define the key denominator

\begin{equation}\label{Den}
\mathcal{D} \equiv
{\tau'_{12}}^2 \left(1 + \frac{\Lambda_2}{\Lambda_1}\right)
+ {\tau'_{23}}^2 \left(1 + \frac{\Lambda_2}{\Lambda_3}\right)
+ 2 \tau'_{12} \tau'_{23}.
\end{equation}

The MMR overlap condition (\ref{newoverlapcond}) then yields the critical value
\begin{equation}\label{c2crit}
c_2^{\rm crit}
= \frac{(1-\tau_{123})(\tau'_{12}+\tau'_{23})}{\mathcal{D}}.
\end{equation}
From (\ref{c3_vs_c2}) -- (\ref{c1_vs_c2}), we obtain
\begin{equation}\label{c1crit}
c_1^{\rm crit}
= \frac{\Lambda_2}{\Lambda_1} \frac{\tau'_{12}}{\mathcal{D}} (1-\tau_{123}),
\end{equation}
and
\begin{equation}\label{c3crit}
c_3^{\rm crit}
= \frac{\Lambda_2}{\Lambda_3} \frac{\tau'_{23}}{\mathcal{D}} (1-\tau_{123}).
\end{equation}
Finally, the critical AMD is given by
\begin{equation}
\begin{aligned}
\mathrm{AMD}^{\rm crit}
&= \frac{1}{2}\Lambda_1 (c_1^{\rm crit})^2 + \Lambda_2 (c_2^{\rm crit})^2 + \Lambda_3 (c_3^{\rm crit})^2 \\
&= \Lambda_2 \frac{(1-\tau_{123})^2}{2\mathcal{D}}.
\end{aligned}
\end{equation}
which is a function of masses and periods.
\subsection{Equal-mass and spacing (EMS) case}

For EMS systems, we have
\begin{equation}
    \frac{\Lambda_2}{\Lambda_1} = \sqrt{\frac{1}{\alpha}}, \quad \frac{\Lambda_2}{\Lambda_3} = \sqrt{\alpha}
\end{equation}
with $\alpha = a_1/a_2 = a_2/a_3$. Then,
\begin{equation}
    \tau'_{12}=\tau'_{23}=\frac{8.41 \epsilon^{1/2}}{(1-\alpha)^3}.
\end{equation}
The critical AMD simplifies to
\begin{equation} \label{amdcritems_eng}
    \text{AMD}^{\rm crit}_{\text{EMS}} = \frac{\Lambda_2 (1-\tau_{123})^2}{2 {\tau'_{12}}^2 (\sqrt{\alpha} + \sqrt{1/\alpha} + 4)}
    \simeq \frac{\Lambda_2 (1-\tau_{123})^2 (1-\alpha)^6}{848.74 \, \epsilon},
\end{equation}
where $\tau_{123}$ is given by Eq.~(\ref{tau123}) and $1-\alpha \ll 1$.

\begin{figure}
    \centering
    \includegraphics[width=\linewidth]{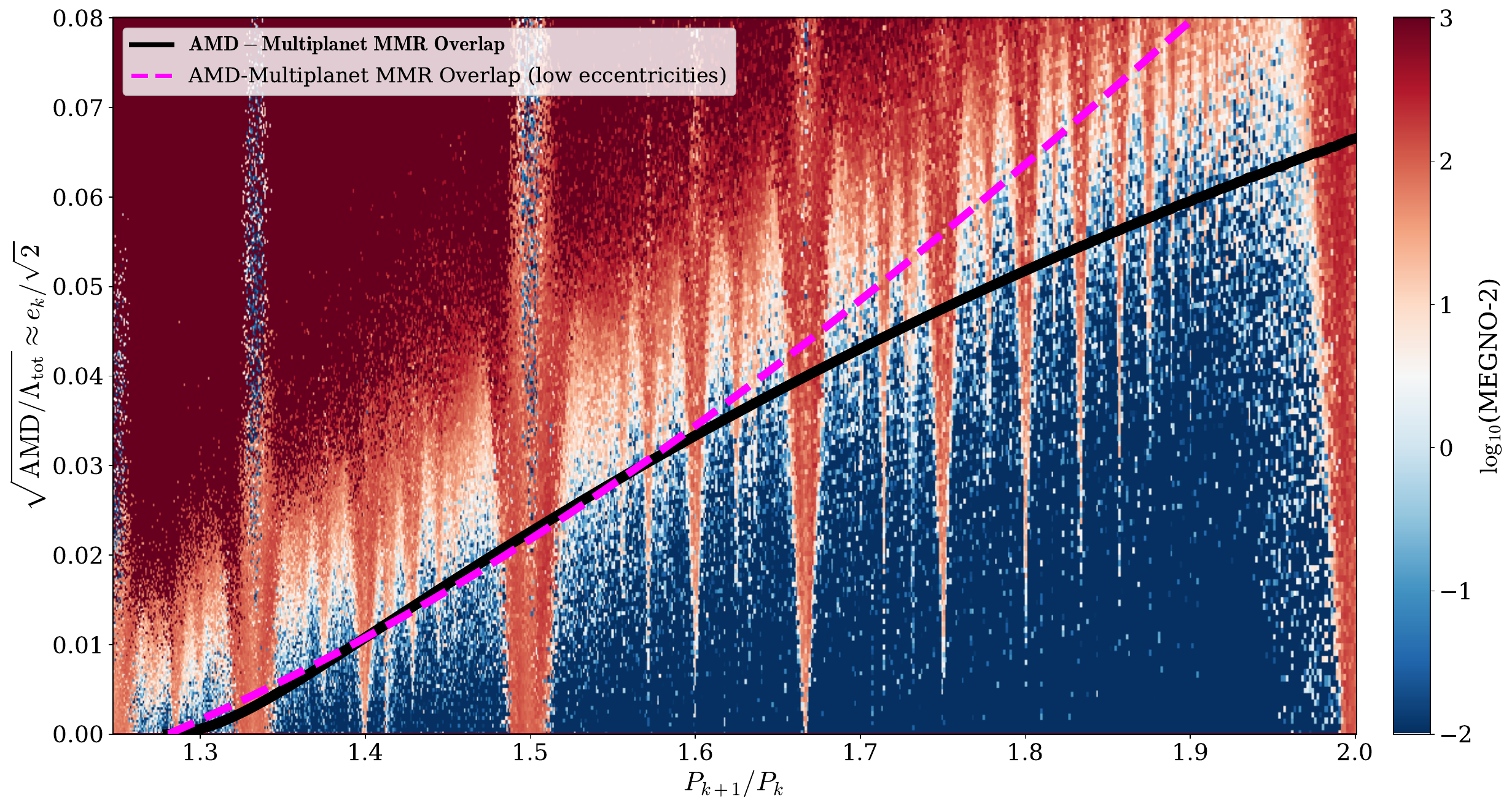}
    \caption{Same configuration as in Fig.~\ref{compMEGNO}. The solid black curve shows the general AMD-stability criterion, while the dashed magenta curve depicts its low‑eccentricity approximation given in (\ref{amdcritems_eng}).}
    \label{approxfig}
\end{figure}

The approximation curve (dashed magenta) and the general AMD-stability criterion curve (solid black) are represented in Fig.~\ref{approxfig}. Up to $e_1 \approx 0.04$, the criterion seems to correctly delimit the chaotic boundary. For higher eccentricity, as expected, the approximation fails.

\section{Optical depth approximation}\label{appendixA}
\begin{figure}
    \centering
    \includegraphics[width=\linewidth]{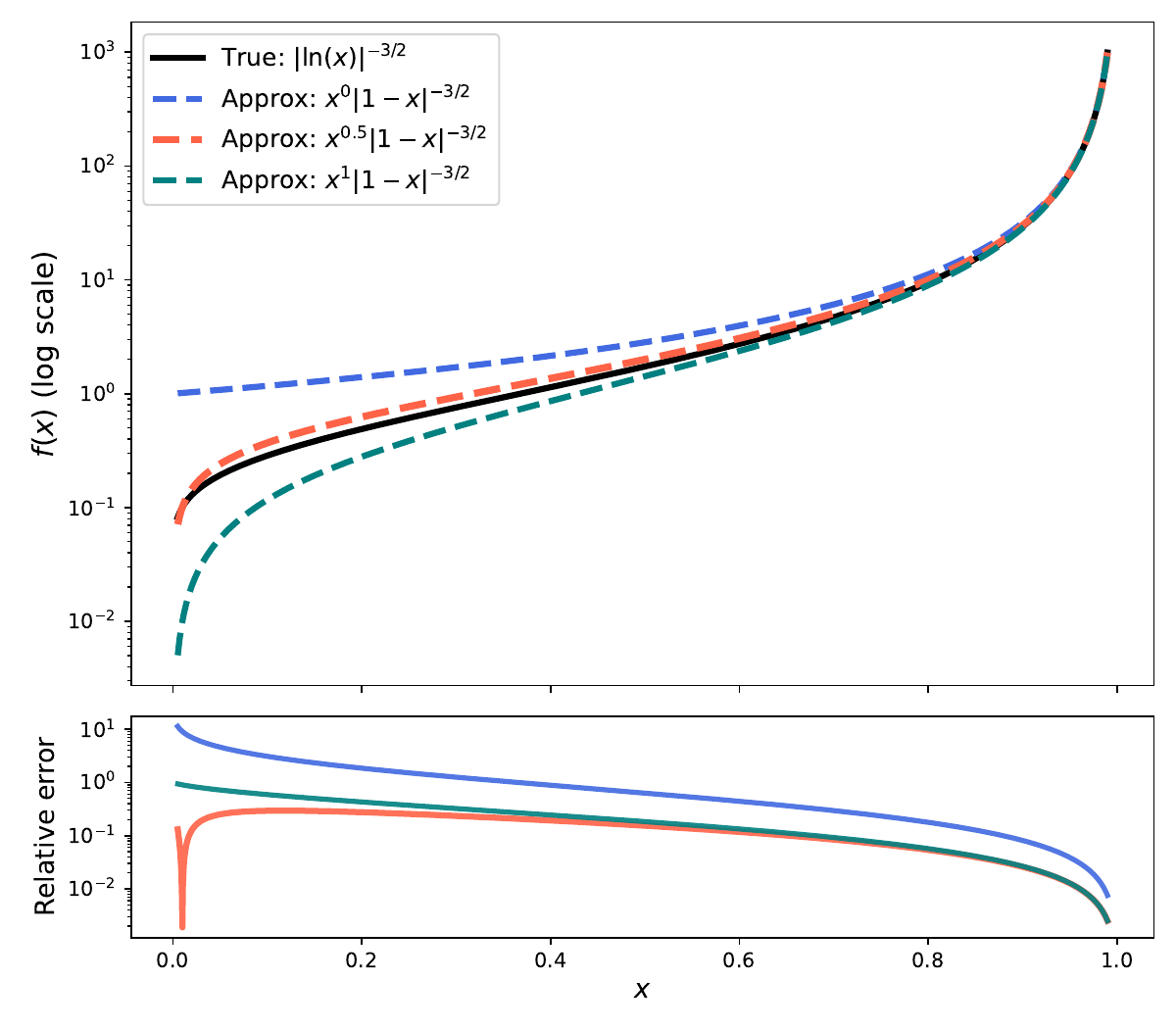}
    \caption{Approximations of the optical depth $\tau$ under the form $f(x)= x^{\eta}\,|1-x|^{-3/2}$ for different values of $\alpha=0, 1/2, 1$. }
    \label{approx_tau_fig}
\end{figure}

The optical depth expression for a pair of planets is given by
\begin{equation}
    \left( \dfrac{1.8 \epsilon^{1/4}}{1-\alpha}\right)^2  |\ln(x)|^{-3/2}
\end{equation}
for $x=(c_i + c_j)/(1-\alpha_{ij})$. In this work, as mentioned in Sect.~\ref{sec3}, we solve the optimization problem of minimizing the AMD of the system under the MMR overlap constraint ($\tau=1$) (see Eq.~\ref{opt_problem}). As the optical depth expression is analytically complicated, we used a simplified expression. For $x\in(0,1)$, the function $|\ln(x)|^{-3/2}$ diverges as $x\to1^-$ and slowly tends to $0$ as $x\to0^+$.
Near $x=1$, a first-order expansion of $\ln(x)$ gives $(x-1)$. Thus, we obtain the following approximation
\begin{equation}
|\ln(x)|^{-3/2}\approx |1-x|^{-3/2}.
\end{equation}
To extend this scaling smoothly over $(0,1)$ while preserving the correct divergence and ensuring finite behavior for $x\to0$, a regularizing prefactor $x^{\eta}$  is introduced, yielding the empirical approximation
\begin{equation}
|\ln(x)|^{-3/2}\;\sim\; x^{\eta}\,|1-x|^{-3/2}.
\end{equation}
This expression reproduces the asymptotic singularity at $x=1$ and provides a convenient analytic surrogate over the full interval for $\eta=1/2$, as we can observe in Fig.~\ref{approx_tau_fig}.

\section{Spring-based model}\label{appendixC}

In this appendix, we describe the spring-based algorithm used to assess the mutual inclinations and longitudes of ascending nodes in three-planet systems. The method is designed to preserve the physical constraints mentioned in Sect.~\ref{sec4}.

We consider $N$ point masses $x_1,\dots,x_N$ in three dimensions, and an
additional fixed point $x_{N+1}$ representing the total angular momentum constraint along $z$-axis. Each mobile point $x_k$ is connected to $x_{k+1}$ by a spring.
The rest length $L_k $ of the spring between $x_k$ and $x_{k+1}$ is chosen to be the magnitude of the planet $k$ (see Eq.~\ref{eq:L_magnitude}):
\begin{equation}
    L_k = |\mathbf{L}_k|.
\end{equation}

The last point $x_{N+1}$ is fixed on the $z$-axis to enforce the total vertical angular momentum vector,
\begin{equation}
    \mathbf{x}_{N+1} = (0, 0, L_{z,\rm tot})
\end{equation}
with $L_{z,\rm tot}$ the desired total angular momentum  (\ref{eq:amvertical}).

If the springs are allowed to relax while a small amount of friction is
applied, the system naturally settles into a configuration in which
\begin{equation}
    |\mathbf{L}_k| = L_k
    \qquad\text{and}\qquad
    \sum_{k=1}^N \mathbf{L}_k \approx (0,0,L_{z,\rm tot}),
\end{equation}
because the fixed point enforces the total $L_{z,\rm tot}$ and the springs enforce the individual $|\mathbf{L}_k|$.

Once the system reaches equilibrium (configuration with the correct
angular momentum norms and correct total direction), the resulting angular momentum vectors
give the inclinations and longitudes of ascending nodes via the following geometric
relations
\begin{equation}
    i_k = \arcsin\!\left(
        \frac{\sqrt{L_{x,k}^2 + L_{y,k}^2}}{L_k}
    \right),
    \qquad
    \Omega_k = \mathrm{atan2}(L_{x,k}, - L_{y,k}).
\end{equation}
In this way,
\begin{itemize}
    \item each spring enforces the magnitude of the angular momentum $|\mathbf{L}_k| = L_k$,
    \item the fixed endpoint enforces the total vertical angular momentum  $L_{z, \rm tot}$ (hence the desired inclination $i_{\rm tot}$).
\end{itemize}
The method is simple, robust, and guarantees that the orbital inclinations
are consistent with both the individual angular momentum magnitudes and the total angular momentum budget of the system.

\end{appendix}
\end{document}